\documentclass[a4paper,11pt]{article}
\usepackage{amsmath,amssymb,color,comment}
\usepackage{xcolor}
\usepackage{slashed, tensor, bm, physics}
\usepackage{caption}
\usepackage{graphicx}
\usepackage{subcaption}
\usepackage{multirow}
\usepackage{float}
\usepackage[compat=1.1.0]{tikz-feynhand}
\usepackage{jheppub} 

\usepackage[T1]{fontenc} 
\usepackage{booktabs} 
\usepackage{tikz-feynman}
\usepackage{enumitem}

\tikzfeynmanset{compat=1.1.0, warn luatex=false}

\title{Thermal wash-in leptogenesis from PQ breaking sector}
\author[a]{Yifei Li,}
\author[a]{Ryosuke Sato,}
\author[b]{and Shonosuke Takeshita}

\affiliation[a\,]{Department of Physics, The University of Osaka, Toyonaka, Osaka 560-0043, Japan}
\affiliation[b\,]{Physics Program, Graduate School of Advanced Science and Engineering, Hiroshima University, Higashi-Hiroshima 739-8526, Japan}

\emailAdd{yifei@het.phys.sci.osaka-u.ac.jp}
\emailAdd{rsato@het.phys.sci.osaka-u.ac.jp}
\emailAdd{shonosuke@hiroshima-u.ac.jp}

\abstract{
  In this paper, we present a QCD axion model that incorporates the wash-in leptogenesis mechanism. The model is a minimal extension of the KSVZ axion model and includes two complex scalar fields. The decay of heavy scalar particles in the PQ sector gives a flavor-dependent asymmetry for the SM quarks, which is converted to $B-L$ asymmetry by scattering processes with Majorana right-handed neutrinos. We show that the observed baryon asymmetry of the Universe can be obtained with $f_a \sim 10^{13}$--$10^{14}~{\rm GeV}$, and it can accommodate the QCD axion dark matter without severe tuning of the initial misalignment angle. The relativistic component of the axion is also thermally produced, and $\Delta N_{\rm eff} \simeq 0.027$ is predicted.
}

\begin{document} 
\begin{flushright}
OU-HET-1344\\
HUPD-2612
\end{flushright}
\maketitle
\flushbottom

\section{Introduction}
Our Universe contains an asymmetry between the number densities of baryons and antibaryons. Precision measurements of the cosmic microwave background (CMB) \cite{Planck:2018vyg, SPT-3G:2025bzu} yield a baryon-to-entropy ratio of $Y_B \equiv n_B/s \simeq 8.7 \times 10^{-11}$. Since baryon-antibaryon annihilation would leave relic abundances of only $Y_B = Y_{\bar B} \sim 10^{-19}$ without an initial baryon asymmetry \cite{Turner:1983anb, Buchmuller:2005eh}, a mechanism for generating the observed baryon asymmetry is therefore required between the end of inflation and big bang nucleosynthesis.
The generation of a baryon asymmetry requires the three Sakharov conditions \cite{Sakharov:1967dj}: (1) baryon number violation, (2) $C$ and $CP$ violation, and (3) a departure from thermal equilibrium. Within the Standard Model (SM), the electroweak transition does not provide the departure from thermal equilibrium needed for successful electroweak baryogenesis \cite{Kajantie:1996mn,DOnofrio:2015gop}, motivating an extension of the SM.
One of the simplest extensions introduces right-handed neutrinos, which account for the nonzero masses of active neutrinos through the seesaw mechanism \cite{Minkowski:1977sc,Yanagida:1979as,Gell-Mann:1979vob,Mohapatra:1979ia,Schechter:1980gr,Schechter:1981cv}. In thermal leptogenesis \cite{Fukugita:1986hr}, the out-of-equilibrium decays of thermally produced right-handed neutrinos generate a lepton asymmetry, which is partially converted into a baryon asymmetry by sphaleron processes.

An alternative mechanism, known as wash-in leptogenesis, was recently proposed in ref.~\cite{Domcke:2020quw}. In this scenario, right-handed neutrinos interact sufficiently rapidly with the thermal plasma to bring lepton-number-violating processes into equilibrium. One might therefore naively expect that no baryon asymmetry can be generated, since these processes do not satisfy the third Sakharov condition. However, a preexisting asymmetry in an additional, approximately conserved charge can induce nonzero chemical potentials in the plasma, allowing these processes to generate a nonzero $B-L$ asymmetry. Such approximately conserved charges arise naturally at high temperatures, where interactions mediated by small Yukawa couplings are out of equilibrium. For example, when the electron Yukawa interaction is out of equilibrium, the right-handed electron asymmetry can serve as an initial charge asymmetry for wash-in leptogenesis \cite{Campbell:1992jd, Cline:1993vv, Cline:1993bd}. An explicit realization is presented, for example, in ref.~\cite{Mukaida:2024eqi}. This mechanism broadens the range of viable scenarios for generating the observed baryon asymmetry.

In this paper, we show that wash-in leptogenesis can be realized in a model featuring a QCD axion \cite{Peccei:1977hh, Peccei:1977ur, Weinberg:1977ma, Wilczek:1977pj}. The QCD axion addresses the strong $CP$ problem \cite{Callan:1976je, Jackiw:1976pf}, another compelling motivation for physics beyond the SM, by dynamically explaining the smallness of the effective QCD vacuum angle, $|\bar\theta| \lesssim 10^{-10}$ \cite{Abel:2020pzs}. It is also a viable dark matter candidate \cite{Preskill:1982cy, Abbott:1982af, Dine:1982ah}. Specifically, we consider a minimal extension of the KSVZ axion model \cite{Kim:1979if, Shifman:1979if}.
The remainder of this paper is organized as follows. In section~\ref{sec:model}, we introduce our model, which incorporates both the QCD axion and the $CP$ violation needed for wash-in leptogenesis. In section~\ref{sec:wash-in leptogenesis}, we calculate the resulting baryon asymmetry by solving the Boltzmann equations together with the chemical equilibrium conditions.
In section~\ref{sec:cosmology}, we discuss the cosmological aspects of the QCD axion in our scenario.
Section~\ref{sec:conclusion} is devoted to conclusions.
In appendix~\ref{sec:A decay}, we show the details of the decay of the heavy pseudoscalar.
In appendix~\ref{sec:loopfunctions}, we summarize the loop functions.
In appendix~\ref{sec:spectator effect}, we show the derivation of the chemical equilibrium relation.

\section{Model}\label{sec:model}
\begin{table}
\centering
\begin{tabular}{c|cccc}
    & $SU(3)_c$ & $SU(2)_L$ & $U(1)_Y$ & $U(1)_{\rm PQ}$ \\\hline
    $D_L$ & $3$ & $1$ & $-1/3$ & $-1$ \\
    $D_R$ & $3$ & $1$ & $-1/3$ & $0$ \\
    $\Phi_a$ & $1$ & $1$ & $0$ & $1$
\end{tabular}
\caption{Matter content of the model. All of the SM fields are neutral under $U(1)_{\rm PQ}$.}\label{tab:model}
\end{table}
We introduce two SM singlet complex scalar fields $\Phi_a~(a=1,2)$ and a single flavor of down-type vector-like quark $D$. This setup can be regarded as one of the minimal extensions of the KSVZ axion model \cite{Kim:1979if, Shifman:1979if}. We assume $\Phi_1$ and $\Phi_2$ have the same PQ charge, and $D_R$ is neutral, the same as the SM quarks, as summarized in table \ref{tab:model}.
Then, we obtain the PQ-invariant interactions between the scalar fields and fermions as
\begin{align}
    {\cal L} =
    -\kappa_a \Phi_a D_L D_{R}^c
    -\kappa'_{aj} \Phi_a D_L d_{Rj}^c
    - y_{d,ij} H^\dagger q_{Li} d_{Rj}^c
    - y'_i H^\dagger q_{Li} D_{R}^c
    + {\rm h.c.} \label{eq:interaction}
\end{align}
We take the following potential term for $\Phi_1$ and $\Phi_2$:
\begin{align}
    V(\Phi_1, \Phi_2)
    = m_{11}^2 |\Phi_1|^2 + m_{22}^2 |\Phi_2|^2 - (m_{12}^2 \Phi_1^\dagger \Phi_2 + {\rm h.c.}) 
     + \frac{1}{2} \lambda_1 |\Phi_1|^4 + \frac{1}{2} \lambda_2 |\Phi_2|^4 + \lambda_3 |\Phi_1|^2 |\Phi_2|^2.
\end{align}
The dimensionless interaction terms $\lambda_1$, $\lambda_2$, and $\lambda_3$ respect a global $U(1)_1 \times U(1)_2$ symmetry, which rotates the PQ fields as $\Phi_1 \to e^{i\alpha_1} \Phi_1$ and $\Phi_2 \to e^{i\alpha_2} \Phi_2$.
However, this symmetry is softly broken by the $m_{12}^2$ term.
Without loss of generality, we can take $m_{12}^2$ to be real and positive.
Note that the domain wall number is $1$ in this model, and there is no stable domain wall-string network.

\subsection{Scalar potential}
We assume $m_{11}^2 + m_{22}^2 < 0$ or $m_{11}^2 m_{22}^2 - m_{12}^4 < 0$ is satisfied to obtain nonzero VEV of $\Phi_1$ and $\Phi_2$, which is parametrized as
\begin{align}
    \langle \Phi_1 \rangle = \frac{f_a}{\sqrt{2}} \cos\beta, \quad
    \langle \Phi_2 \rangle = \frac{f_a}{\sqrt{2}} \sin\beta,
\end{align}
where $f_a > 0$. From the stationary conditions, we obtain the following relations for $f_a$ and $\beta$:
\begin{align}
    \lambda_2 m_{12}^2 \tan^4\beta + (-\lambda_2 m_{11}^2 + \lambda_3 m_{22}^2) \tan^3\beta + (-\lambda_3 m_{11}^2 + \lambda_1 m_{22}^2) \tan\beta - \lambda_1 m_{12}^2 &= 0 ,\nonumber\\
    \frac{1}{\lambda_1 \cos^2\beta + \lambda_2 \sin^2\beta + \lambda_3} \left( \frac{4 m_{12}^2}{\sin 2\beta} - 2m_{11}^2 - 2m_{22}^2 \right) &= f_a^2.
\end{align}

$\Phi_1$ and $\Phi_2$ are expanded around the vacuum as 
\begin{align}
    \Phi_1 &= \frac{1}{\sqrt{2}} (f_a\cos\beta + s_1 + i a_1), \\
    \Phi_2 &= \frac{1}{\sqrt{2}} (f_a\sin\beta + s_2 + i a_2).
\end{align}
The mass eigenstates $s$, $S$, $a$, and $A$ are expressed in terms of the original fields as follows:
\begin{align}
    \mqty( s_1 \\ s_2 ) = \mqty( \cos\alpha & -\sin\alpha \\ \sin\alpha & \cos\alpha ) \mqty( s \\ S ), \\
    \mqty( a_1 \\ a_2 ) = \mqty( \cos\beta & -\sin\beta \\ \sin\beta & \cos\beta ) \mqty( a \\ A ).
\end{align}
The mass eigenvalues of $a$ and $A$ are
\begin{align}
    m_a^2 = 0, \qquad
    m_A^2 = \frac{m_{12}^2}{\sin\beta\cos\beta}.
\end{align}
Also $m_s$, $m_S$, and $\alpha$ can be obtained from
\begin{align}
    \mqty( c_\alpha & s_\alpha \\ -s_\alpha & c_\alpha)
    \mqty( m_{11}^2 + \frac{3}{2}\lambda_1 f_a^2 c^2_\beta + \frac{1}{2}\lambda_3 f_a^2 s^2_\beta & -m_{12}^2 + \lambda_3 f_a^2 s_\beta c_\beta \\
    -m_{12}^2 + \lambda_3 f_a^2 s_\beta c_\beta & m_{22}^2 + \frac{3}{2}\lambda_2 f_a^2 s^2_\beta + \frac{1}{2} \lambda_3 f_a^2 c^2_\beta)
    \mqty( c_\alpha & -s_\alpha \\ s_\alpha & c_\alpha)
    =
    \mqty( m_s^2 &  \\  & m_S^2 ),
\end{align}
where $c_\alpha = \cos\alpha$ and  $s_\alpha = \sin\alpha$, and the same for $\beta$.

The massless scalar boson $a$ corresponds to the Nambu-Goldstone (NG) boson from spontaneous breaking of $U(1)_{\rm PQ}$ symmetry, i.e., the QCD axion.
$A$ also becomes massless in the limit of $m_{12}^2 \to 0$. Thus, this $A$ can be regarded as a pseudo NG boson (pNGB) from spontaneous breaking of $U(1)_1 \times U(1)_2$. Note that $\kappa_a$ and $\kappa'_{aj}$ couplings also explicitly break $U(1)_1 \times U(1)_2$ symmetry. Thus, one-loop radiative corrections can feed the mass of $A$, and it would be natural to assume $m_A^2/f_a^2 \gtrsim \kappa_a^2/16\pi^2$ and ${\kappa'_{aj}}^2/16\pi^2$.

\subsection{Interaction between PQ scalars and fermions}
Here we take a basis in which $D$ is a mass eigenstate with real positive mass, then,
$\kappa'_{1j} \langle\Phi_1\rangle + \kappa'_{2j} \langle\Phi_2\rangle = 0$,
${\rm Re}(\kappa_1 \langle\Phi_1\rangle + \kappa_2 \langle\Phi_2\rangle) = m_D (>0)$, and
${\rm Im}(\kappa_1 \langle\Phi_1\rangle + \kappa_2 \langle\Phi_2\rangle) = 0$ are satisfied. Thus, in this mass basis, $\kappa_a$ and $\kappa'_{aj}$ satisfy
\begin{align}
    \kappa'_{11} \cos\beta + \kappa'_{21} \sin\beta &= 0, \\
    \kappa'_{12} \cos\beta + \kappa'_{22} \sin\beta &= 0, \\
    \kappa'_{13} \cos\beta + \kappa'_{23} \sin\beta &= 0, \\
    {\rm Re}\kappa_1 \cos\beta + {\rm Re}\kappa_2 \sin\beta &= \sqrt{2} m_D/f_a, \\
    {\rm Im}\kappa_1 \cos\beta + {\rm Im}\kappa_2 \sin\beta &= 0.
\end{align}
By using an appropriate phase redefinition of the right-handed quarks $d_i$, all of $\kappa'_{ai}$ can be taken to be real, but the phases of $\kappa_1$ and $\kappa_2$ cannot be removed. Thus, we should have physical CP violation if $\kappa_a$ has a complex phase.

We obtain the following interaction terms for scalar mass eigenstates:
\begin{align}
    {\cal L}
    =
    &-a \bar D (ik_a P_L - ik_a^* P_R) D
    -A \bar D (ik_A P_L - ik_A^* P_R) D \nonumber\\
    &-s \bar D (k_s P_L + k_s^* P_R) D
    -S \bar D (k_S P_L + k_S^* P_R) D \nonumber\\
    &-k'_{ai} a (i\bar d_i P_L D - i\bar D P_R d_i)
    -k'_{Ai} A (i\bar d_i P_L D - i\bar D P_R d_i) \nonumber\\
    &-k'_{si} s (\bar d_i P_L D + \bar D P_R d_i)
    -k'_{Si} S (\bar d_i P_L D + \bar D P_R d_i). \label{eq:interaction in mass basis}
\end{align}
$k$ and $k'$ are expressed in terms of $\kappa$ and $\kappa'$ as follows:
\begin{align}
    \mqty( k_a \\ k_A ) = \frac{1}{\sqrt 2} \mqty( \cos\beta & \sin\beta \\ -\sin\beta & \cos\beta ) \mqty( \kappa_1 \\ \kappa_2 ), \\
    \mqty( k_s \\ k_S ) = \frac{1}{\sqrt 2} \mqty( \cos\alpha & \sin\alpha \\ -\sin\alpha & \cos\alpha ) \mqty( \kappa_1 \\ \kappa_2 ), \\
    \mqty( k'_{ai} \\ k'_{Ai} ) = \frac{1}{\sqrt 2} \mqty( \cos\beta & \sin\beta \\ -\sin\beta & \cos\beta ) \mqty( \kappa'_{1i} \\ \kappa'_{2i} ), \\
    \mqty( k'_{si} \\ k'_{Si} ) = \frac{1}{\sqrt 2} \mqty( \cos\alpha & \sin\alpha \\ -\sin\alpha & \cos\alpha ) \mqty( \kappa'_{1i} \\ \kappa'_{2i} ).
\end{align}
Note that
\begin{align}
    k_a = \frac{m_D}{f_a}, \qquad k'_{ai} = 0.
\end{align}

\subsection{The QCD axion and EFT}
Let us discuss the EFT after integrating out heavy particles: $D$ quarks, $A$, $s$, and $S$.
In the EFT, the $\theta$-term and the axion-gluon coupling are given as
\begin{align}
    {\cal L}_{\rm eff.} = \frac{g_s^2}{32\pi^2} (\bar\theta_{\rm UV} + \delta\theta + \frac{a}{f_a}) G_{\mu\nu} \tilde G^{\mu\nu},
\end{align}
where $\bar\theta_{\rm UV}$ is the UV $\bar\theta$-angle, and $\delta\theta$ is a finite contribution from $D$ fermion loop.
Non-perturbative QCD effects give the axion an effective potential. The axion $a$ can absorb $\bar\theta_{\rm UV} + \delta\theta$ because they just induce a constant shift of $a$. Thus, the effective $\bar\theta$ angle vanishes at its potential minimum \cite{Vafa:1984xg}.

Physical strong CP violation can be induced from CP-violating dimension-6 operators \cite{Bedi:2022qrd,Choi:2023bou}. This effect adds an axion tadpole term, and a nonzero effective $\bar\theta$ is induced. Here we take a basis given in ref.~\cite{Grzadkowski:2010es}.
At tree level, the $D$ quark exchanging diagram gives \cite{Alves:2025owr}
\begin{align}
    {\cal L} &\ni 
    C_{Hq,ij}^{(1)} (H^\dagger i \overleftrightarrow{D}_\mu H) (\bar q_{Li} \gamma^\mu q_{Lj})
    + C_{Hq,ij}^{(3)} (H^\dagger i \overleftrightarrow{D}_\mu \tau^a H) (\bar q_{Li} \gamma^\mu \tau^a q_{Lj})\nonumber\\
    &\quad+ \left(C_{dH,ij} |H|^2 q_{Li} d_{Rj}^c H^\dagger + {\rm h.c.}\right),
\end{align}
where the Wilson coefficients behave as
\begin{align}
    C_{Hq,ij}^{(1)} \sim \frac{{y'_i}^* y'_j}{m_D^2}, \qquad
    C_{Hq,ij}^{(3)} \sim \frac{{y'_i}^* y'_j}{m_D^2}, \qquad
    C_{dH,ij} \sim \frac{{y'_i} {y'_k}^* y_{d,kj}}{m_D^2}.
\end{align}
Since $\bar\theta$ is a flavor singlet, the contribution from these operators should appear as a flavor singlet combination. However, the simplest flavor singlet combinations ${\rm tr}C_{Hq}^{(1)}$,
${\rm tr}C_{Hq}^{(3)}$, and 
${\rm tr}[C_{dH} y_d^{-1}]$ are real, and contributions from these operators should be suppressed by higher orders of Yukawa couplings.

At one-loop level, a chromo EDM operator can appear as
\begin{align}
    {\cal L} \sim C_{dG,ij} (\bar q_{Li} \sigma^{\mu\nu} T^a d_{Rj}) H G^a_{\mu\nu} + h.c., \qquad
    {\rm Im} C_{dG,ij} \sim {\rm Im}\frac{{y'_i}^* k'_{Aj} k_A^*}{16\pi^2 m_A^2}.
\end{align}
Also, at two-loop level, the Weinberg operator appears as \cite{Abe:2017sam}
\begin{align}
    {\cal L} \sim C_{\tilde G} f^{ABC} \tilde G_{\mu}^{A\nu} G_{\nu}^{B\rho} G_{\rho}^{C\mu}, \qquad
    C_{\tilde G} \sim \frac{{\rm Im}k_A^2}{(16\pi^2)^2 m_A^2}.
\end{align}
Although nonzero $\bar\theta$ could be induced from those operators, their effects are suppressed as $\delta\theta \sim (\Lambda_{\rm QCD}/m_D)^2$ \cite{Pospelov:1997uv,Choi:2023bou}. As we will see in the next section, $m_A$ and $m_D$ are typically of the order of $10^{12}~{\rm GeV}$.
Thus, their contribution to $\bar\theta$ is negligible compared to the current upper bound $10^{-10}$ \cite{Abel:2020pzs}, and even smaller than the Standard Model CKM contribution $\sim 10^{-19}$ \cite{Georgi:1986kr}.
Therefore, even though the PQ breaking sector has physical CP violation, this does not jeopardize the QCD axion as a solution of the strong CP problem.

\subsection{Decay of heavy particles}
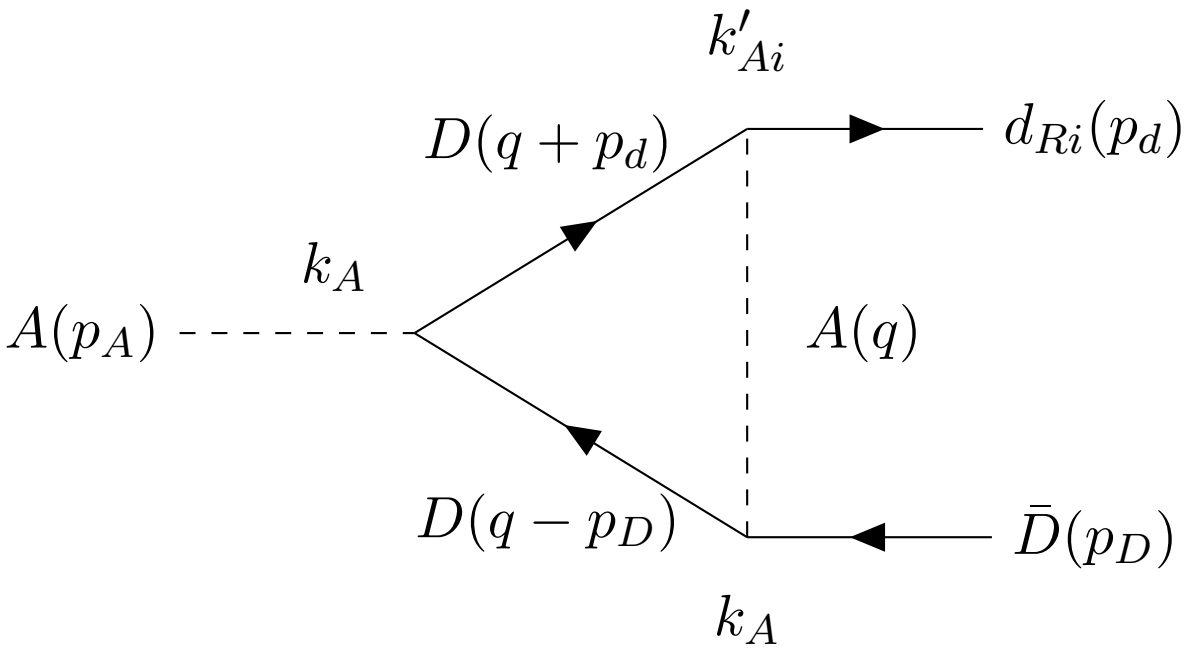
\begin{figure}[t]
\centering
\begin{tikzpicture}
  \node (Ain)  at (-2.2, 0)       {$A(p_A)$};
  \coordinate (vA) at (0, 0)       {};
  \coordinate (vd) at (2.2, 1.35)  {};
  \coordinate (vD) at (2.2,-1.35)  {};
  \node (dout) at (4.5, 1.35)     {$d_{Ri}(p_d)$};
  \node (Dbout) at (4.5,-1.35)    {$\bar D(p_D)$};

  \draw[/tikzfeynman/scalar]  (Ain) -- (vA);
  \draw[/tikzfeynman/fermion] (vA) -- node[pos=0.4,above=11pt] {$D(q+p_d)$} (vd);
  \draw[/tikzfeynman/fermion] (vd) -- (dout);
  \draw[/tikzfeynman/fermion] (Dbout) -- (vD);
  \draw[/tikzfeynman/fermion] (vD) -- node[pos=0.6,below=11pt] {$D(q-p_D)$} (vA);
  \draw[/tikzfeynman/scalar]  (vD) -- (vd);

  \node[above=7pt of vd] {$k'_{Ai}$};
  \node[below=7pt of vD] {$k_A$};
  \node[above left=4pt and 5pt of vA] {$k_A$};
  \node[right=7pt of {$(vd)!0.5!(vD)$}] {$A(q)$};
\end{tikzpicture}
\caption{One-loop diagram for $A \to \bar D d_{Ri}$.}\label{fig:A decay one-loop}
\end{figure}
In the current model, the decay of heavy particles gives the initial asymmetry for wash-in leptogenesis. 
We assume $2m_D < m_A \ll m_s,~m_S$ for simplicity of the analysis.
In this case, the dominant contribution comes from $D$ and $A$ decay. Here, we briefly summarize the decay widths of the main channels for those particles.

Let us discuss the decay channel of $A$. For details, see appendix \ref{sec:A decay}.
At tree level, the decay widths of the fermion channels are
\begin{align}
    \Gamma(A \to \bar D d_{Ri}) = \Gamma(A \to D \bar d_{Ri}) &= \frac{N_c |k'_{Ai}|^2 m_A}{16\pi} (1-\xi)^2, \label{eq:Gammad}\\
    \Gamma(A \to \bar D D) &= \frac{N_c m_A}{8\pi} [({\rm Re}k_A)^2 (1-4\xi)^{1/2}+ ({\rm Im}k_A)^2 (1-4\xi)^{3/2}], \label{eq:GammaAD}
\end{align}
where $\xi = m_D^2/m_A^2$.
$A$ can decay into three axions.
For $m_A \ll m_{s,S}$, we obtain
\begin{align}
    \Gamma(A\to 3a) &= \frac{m_A^9}{46080 \pi^3 f_a^4} \left( \frac{1}{m_s^2} - \frac{1}{m_S^2} \right)^2 \sin^2 (2\alpha-2\beta).
\end{align}
We neglect this channel in the following analysis because it is suppressed by $m_A^8/f_a^4 m_{s,S}^4$ compared to the two-body decay channels.
One-loop correction gives CP asymmetry between $A\to \bar D d_{Ri}$ and $D \bar d_{Ri}$. For $m_A \ll m_{s,S}$, the dominant contribution comes from the diagram shown in figure \ref{fig:A decay one-loop} and we obtain
\begin{align}
    \frac{\Gamma(A\to\bar D d_{Ri}) - \Gamma(A\to D \bar d_{Ri})}{\Gamma(A\to\bar D d_{Ri}) + \Gamma(A\to D \bar d_{Ri})} = \frac{{\rm Im}(k_A^2)}{8\pi} \frac{\xi\sqrt{1-4\xi}}{1-\xi} \theta\left(\frac{1}{4}-\xi\right).
    \label{eq:CP_Asym}
\end{align}
Note that the above equation holds for each flavor $i=1,2,$ and $3$.
We can see that $m_A > 2m_D$ should be satisfied to obtain nonzero CP asymmetry.
Also, this CP asymmetry is suppressed for $\xi \ll 1$, i.e., $m_D \ll m_A$. This is because, in $m_D=0$ limit, $k_A$ can be rotated into a real number and there is no physical CP violating phase angle.

The vector-like quark $D$ mainly decays into left-handed quark $q_L$ and the Higgs doublet \cite{Ibe:2021ctf}, and its decay widths at tree level are
\begin{align}
    \Gamma(D \to u_{L,i} H^-) = \Gamma(D \to d_{L,i} H^{0\ast}) = \frac{|y'_{i}|^2 m_D}{32\pi}.
\end{align}

\section{Baryon asymmetry in the Universe}\label{sec:wash-in leptogenesis}
In this section, we show that the decay of $A$ gives a nonzero initial conserved charge for the wash-in leptogenesis scenario, and we obtain the observed baryon asymmetry. For simplicity, we assume $A$ and $D$ dominantly couple to the first-generation quarks in eqs.~(\ref{eq:interaction}, \ref{eq:interaction in mass basis}), i.e., we neglect $k'_{A2}$, $k'_{A3}$, $y'_2$, and $y'_3$.
We also assume that the mass of the lightest right-handed neutrino is $M_1 \sim 10^8~{\rm GeV}$.

Let us briefly review the wash-in leptogenesis \cite{Domcke:2020quw} and describe the cosmological history in the current setup. The Lagrangian of right-handed neutrinos is given as
\begin{align}
    {\cal L} \ni -\frac{1}{2} M_i N_{Ri}^{c2} - y_{\nu,ij} \tilde H^\dagger \ell_{Li} N_{Rj}^c + {\rm h.c.}
\end{align}
If the right-handed neutrinos are in thermal equilibrium, $B-L$ charge is not conserved, and one could naively expect $B-L$ to become zero in such a case. However, if there is some nonzero conserved charge, the chemical equilibrium point can be shifted from $B-L = 0$.
To obtain $m_\nu \sim 0.05~{\rm eV}$ with $M_1 \sim 10^8~{\rm GeV}$, the neutrino Yukawa coupling should be $y_\nu \sim 10^{-4}$, which is similar to Yukawa couplings for first/second generation fermions. Thus, right-handed neutrinos couple to thermal plasma only when $T \sim M_1$, and decouple at high temperature.

After the end of inflation, we assume $A$ and $D$ are thermalized once.
CP violation in the decay of $A$ provides asymmetry in the right-handed quarks as discussed in the previous section. This asymmetry is a source of nonzero initial conserved charge for the wash-in leptogenesis. The decay of $A$ happens at $T \sim m_A$. $B-L$ is conserved at this stage because the right-handed neutrinos decouple from the thermal plasma.

Right-handed neutrinos start to couple when the temperature approaches $M_1$ and they are thermalized once. Although the $B-L$ breaking interaction becomes active, we obtain nonzero $B-L$ at equilibrium because of the existence of a nonzero conserved charge. Since we assume $M_1 \sim 10^8~{\rm GeV}$, our scenario corresponds to regime (iv) in ref.~\cite{Domcke:2020quw}. In this regime, the conserved charges in the quark sector are $2B_1-B_2-B_3$ and $u-d$. Here $B_i$ is the baryon number of the $i$-th generation quarks, and $u$ and $d$ are the numbers of right-handed quarks for each flavor. Then, from the chemical equilibrium condition, we obtain \cite{Domcke:2020quw}
\begin{align}
    Y_{B-L} = -\frac{7}{17} Y_{u-d},
\end{align}
where $Y_X \equiv n_X/s$. Note that $Y_{B-L}$ does not depend on $Y_{2B_1 - B_2 - B_3}$ in this regime though $2B_1-B_2-B_3$ is still conserved.

Finally, at $T\sim M_1$, $N_1$ decays, and the $B-L$ breaking interaction freezes again. The baryon number is determined as \cite{Khlebnikov:1988sr}
\begin{align}
    Y_B = \frac{28}{79} Y_{B-L} = -\frac{28}{79}\frac{7}{17} Y_{u-d}. \label{eq:B from u-d}
\end{align}
Thus, we need to evaluate $Y_{u-d}$ obtained from $A$ and $D$ decay by solving the Boltzmann equations.

\subsection{Boltzmann equations}\label{sec:boltzmann eq}
Here we derive the Boltzmann equations to determine the initial asymmetry $Y_{u-d}$ for the wash-in leptogenesis. Since $A \leftrightarrow \bar D d_{R1},~D\bar d_{R1}$ decay/inverse-decay generate $u-d$, we need to track the time evolution of $Y_A$ and the asymmetry in $D$ quark, $Y_{\Delta D} \equiv Y_D - Y_{\bar D}$. Thus, we derive three equations to describe the evolution of $Y_{u-d}$, $Y_A$, and $Y_{\Delta D}$.

\subsubsection*{Chemical equilibrium and spectator effect}
To derive the Boltzmann equations, we take the spectator effects of equilibrated SM processes into account \cite{Buchmuller:2001sr, Nardi:2005hs, Garbrecht:2014kda}. At the typical temperature regime $T \in (10^{11\text{--}12},\,10^{13})~{\rm GeV}$ of interest, we assume only strong sphaleron and top Yukawa processes get equilibrated.
Therefore, we have the following 14 conserved charges in the SM sector:
\begin{equation}
    Y,~ \frac{B}{3}-L_1,~\frac{B}{3}-L_2,~\frac{B}{3}-L_3,~ e,~ 2B_1-B_2-B_3,~ u-d,~ d-s,~ B_1-B_2,~ \mu,~ u-c,~ \tau,~ d-b,~ B.
\end{equation}
Our notation for the conserved charges is the same as in ref.~\cite{Domcke:2020quw}. Note that they are conserved by the SM interactions, but they can be violated by $A$ and $D$ interactions.
We denote the yield of the conserved charge $C$ stored in the SM particles as $Y_C$, which can be written in terms of $Y_{\Delta D}$ and $Y_{u-d}$.
$D$ carries hypercharge $-1/3$ and the total hypercharge of the plasma is $0$, which leads to 
    \begin{equation}
        Y_{Y}=\frac{1}{3} Y_{\Delta D}.
    \end{equation}
Since we assume $A$ and $D$ dominantly couple to the first-generation quarks in eqs.~(\ref{eq:interaction}, \ref{eq:interaction in mass basis}), we can assign $B=B_1 = 1/3$ and $B_2 = B_3 = L = 0$ for $D$.
Then, we obtain
    \begin{align}
        Y_{B/3-L_\alpha} &= - \frac{1}{9} Y_{\Delta D}, \\
        Y_{2B_1-B_2-B_3} &= - \frac{2}{3} Y_{\Delta D}, \\
        Y_{B_1-B_2} &= - \frac{1}{3} Y_{\Delta D}, \\ 
        Y_B &= - \frac{1}{3} Y_{\Delta D}.
    \end{align}
Among the right-handed SM fermions, only $d$ is produced in $A$ decays, so we have
    \begin{align}
        Y_{u-d} = - Y_{d-s} = - Y_{d-b}, \\
        Y_{u-c} = Y_e = Y_\mu= Y_\tau = 0. 
    \end{align}
$Y_{u-d} = - Y_{d-s} = - Y_{d-b}$ can be nonzero if CP symmetry is violated in $A$ decay.
We define a column vector $\vec{Y}$ of the yields of particle species asymmetry as
\begin{align}
    \vec{Y} \equiv (&Y_{\Delta e_R},Y_{\Delta \mu_R},Y_{\Delta \tau_R},Y_{\Delta \ell_{L1}},Y_{\Delta \ell_{L2}},Y_{\Delta \ell_{L3}},Y_{\Delta u_R},Y_{\Delta c_R},Y_{\Delta t_R},\nonumber\\
    &Y_{\Delta d_R},Y_{\Delta s_R},Y_{\Delta b_R},Y_{\Delta q_{L1}},Y_{\Delta q_{L2}},Y_{\Delta q_{L3}},Y_{\Delta H})^T,
\end{align}
and $\vec{Y}_C$ of the conserved charges as
\begin{align}
    \vec{Y}_C \equiv (&Y_Y,Y_{B/3-L_1},Y_{B/3-L_2},Y_{B/3-L_3},Y_e,Y_{2B_1-B_2-B_3},\nonumber\\
    &Y_{u-d},Y_{d-s},Y_{B_1-B_2},Y_\mu,Y_{u-c},Y_\tau,Y_{d-b},Y_{B})^T.
\end{align}
Solving chemical equilibrium conditions with strong sphaleron and top Yukawa interactions,
$\vec{Y}$ can be written by $\vec{Y}_C$ as \cite{Fong:2015vna}
\begin{align}
    \vec{Y} = \chi Q^T (Q \chi Q^T)^{-1} \vec{Y}_C. \label{eq:chemical equilibrium}
\end{align}
For details, see appendix \ref{sec:spectator effect}.
Here, $\chi$ is the matrix that stands for the multiplicity of the SM particles,
\begin{equation}
    \chi \equiv \mathrm{diag}(1,1,1,2,2,2,3,3,3,3,3,3,6,6,6,4), \label{eq:chi matrix}
\end{equation}
and the charge assignment matrix $Q$ is a $14\times 16$ matrix defined as
\begin{equation}
    Q \equiv \left(
        \begin{matrix}
           Q_Y \\
           Q_{B/3-L_1} \\
           Q_{B/3-L_2} \\
           Q_{B/3-L_3} \\
           Q_{e} \\
           Q_{2B_1-B_2-B_3} \\
           Q_{u-d} \\
           Q_{d-s} \\
           Q_{B_1-B_2} \\
           Q_{\mu} \\
           Q_{u-c} \\
           Q_{\tau} \\
           Q_{d-b} \\
           Q_{B}
        \end{matrix}
    \right), \label{eq:Q matrix}
\end{equation}
where 
\begin{align}
    Q_Y &= (-1,-1,-1,-1/2,-1/2,-1/2,2/3,2/3,2/3, \nonumber\\
        &\hspace{10em} {-}1/3,-1/3,-1/3,1/6,1/6,1/6,1/2), \\
    Q_{B/3-L_1} &= (-1,0,0,-1,0,0,1/9,1/9,1/9,1/9,1/9,1/9,1/9,1/9,1/9,0), \\
    Q_{B/3-L_2} &= (0,-1,0,0,-1,0,1/9,1/9,1/9,1/9,1/9,1/9,1/9,1/9,1/9,0), \\
    Q_{B/3-L_3} &= (0,0,-1,0,0,-1,1/9,1/9,1/9,1/9,1/9,1/9,1/9,1/9,1/9,0), \\
    Q_{e} &= (1,0,0,0,0,0,0,0,0,0,0,0,0,0,0,0), \\
    Q_{2B_1-B_2-B_3} &= (0,0,0,0,0,0,2/3,-1/3,-1/3,\nonumber\\
    &\hspace{10em} 2/3,-1/3,-1/3,2/3,-1/3,-1/3,0), \\
    Q_{u-d} &= (0,0,0,0,0,0,1,0,0,-1,0,0,0,0,0,0), \\
    Q_{d-s} &= (0,0,0,0,0,0,0,0,0,1,-1,0,0,0,0,0), \\
    Q_{B_1-B_2} &= (0,0,0,0,0,0,1/3,-1/3,0,1/3,-1/3,0,1/3,-1/3,0,0), \\
    Q_{\mu} &= (0,1,0,0,0,0,0,0,0,0,0,0,0,0,0,0), \\
    Q_{u-c} &= (0,0,0,0,0,0,1,-1,0,0,0,0,0,0,0,0), \\
    Q_{\tau} &= (0,0,1,0,0,0,0,0,0,0,0,0,0,0,0,0), \\
    Q_{d-b} &= (0,0,0,0,0,0,0,0,0,1,0,-1,0,0,0,0), \\
    Q_{B} &= (0,0,0,0,0,0,1/3,1/3,1/3,1/3,1/3,1/3,1/3,1/3,1/3,0).
\end{align}
By using eq.~\eqref{eq:chemical equilibrium}, we can linearly express $Y_{\Delta H}, Y_{\Delta d_{R1}}$, and $Y_{\Delta q_{L1}}$ by $Y_{\Delta D}$ and $Y_{u-d}$ as
\begin{align}
    Y_{\Delta H} &= \frac{12}{23} Y_{\Delta D} - \frac{10}{23} Y_{u-d}, \label{eq:decomp_H} \\
    Y_{\Delta q_{L1}} &= -\frac{31}{46} Y_{\Delta D} +\frac{11}{23} Y_{u-d}, \label{eq:decomp_Q1} \\
    Y_{\Delta d_{R1}} &= - \frac{15}{92} Y_{\Delta D} - \frac{17}{23}Y_{u-d}. \label{eq:decomp_d}
\end{align}

\subsubsection*{Boltzmann equations}
Here we present the Boltzmann equations for $Y_A$, $Y_{u-d}$, and $Y_{\Delta D}$. We consider the decay and inverse-decay of $A$, $A\leftrightarrow \bar D d_{R1},~D\bar d_{R1},~\bar D D$,  and the decay and the inverse-decay of $D$, $D \leftrightarrow q_L H^*$. 
We neglect $2\to 2$ scattering processes for simplicity.
As is well known in the context of thermal leptogenesis \cite{Nardi:2007jp,Hahn-Woernle:2009jyb,Blanchet:2012bk}, this approximation is expected to be reasonably good in the strong washout regime, while scattering processes may give sizable corrections in the weak washout regime.
The Boltzmann equations for $Y_A$, $Y_{u-d}$, and $Y_{\Delta D}$ are
\begin{align}
    \frac{d Y_A}{d z} =& - \gamma_A (Y_A - Y_A^{\mathrm{eq}}), \label{eq:bol_eq_1}\\
    \frac{d Y_{u-d}}{d z} =& -\epsilon \gamma_A (Y_A - Y_A^{\mathrm{eq}}) + \gamma_d Y_{\Delta d_{R1}} \frac{Y_A^{\mathrm{eq}}}{Y_{d_{R1}}^{\mathrm{eq}}} - \gamma_d Y_{\Delta D} \frac{Y_A^{\mathrm{eq}}}{Y_{D}^{\mathrm{eq}}}, \label{eq:bol_eq_2} \\
    \frac{d Y_{\Delta D}}{d z} =& -\epsilon \gamma_A (Y_A - Y_A^{\mathrm{eq}}) + \gamma_d Y_{\Delta d_{R1}} \frac{Y_A^{\mathrm{eq}}}{Y_{d_{R1}}^{\mathrm{eq}}} - \gamma_d Y_{\Delta D} \frac{Y_A^{\mathrm{eq}}}{Y_{D}^{\mathrm{eq}}} \nonumber \\
    &  -\gamma_D Y_{\Delta D} + \gamma_D Y_{\Delta q_{L1}} \frac{Y_D^{\mathrm{eq}}}{Y_{q_{L1}}^{\mathrm{eq}}} - \gamma_D Y_{\Delta H} \frac{Y_D^{\mathrm{eq}}}{Y_{H}^{\mathrm{eq}}}, \label{eq:bol_eq_3}
\end{align}
where $z \equiv m_A/T$.
$Y_{\Delta H}$, $Y_{\Delta q_{L1}}$, and $Y_{\Delta d_{R1}}$ in the right-hand side should be replaced by eqs.~(\ref{eq:decomp_H}, \ref{eq:decomp_Q1}, \ref{eq:decomp_d}), respectively. Here $\epsilon$ is the CP asymmetry in the $A$ decay;
\begin{equation}
    \epsilon = \frac{\Gamma(A\to\bar D d) - \Gamma(A\to D \bar d)}{\Gamma_A},
\end{equation}
where $\Gamma_A$ is the total decay rate of $A$. $\gamma$'s are thermally averaged reaction rates normalized by the Hubble rate, which are defined as
\begin{align}
    \gamma_A(z) &= \frac{z \Gamma_A}{H(T=m_A)} \frac{K_1(z)}{K_2(z)}, \\
    \gamma_d(z) &= \frac{z \Gamma_{\mathrm{tree}}(A \rightarrow \bar{D}d)}{H(T=m_A)} \frac{K_1(z)}{K_2(z)}, \label{eq:gammad} \\
    \gamma_{D}(z) &= \frac{z \Gamma_{\mathrm{tree}}(D \rightarrow q_{L1} H^\ast)}{H(T=m_A)} \frac{K_1(\sqrt{\xi}z)}{K_2(\sqrt{\xi}z)},
\end{align}
where $\xi = m_D^2/m_A^2$ and $K_n(z)$ is the $n$th-order second-kind modified Bessel function.
The Hubble rate is given by $H(T) = \sqrt{\pi^2 g_*/90}\, T^2/M_{\rm Pl}$, where $M_{\rm Pl} \simeq 2.435 \times 10^{18}~{\rm GeV}$ is the reduced Planck mass and $g_*$ is the effective number of relativistic degrees of freedom for the energy density.
Note that we used Maxwell-Boltzmann distribution for $A$ and $D$ as an approximation.
The equilibrium values of yield are 
\begin{align}
    Y_A^{\mathrm{eq}} &= \frac{45}{4 \pi^4 g_{*s}} z^2 K_2(z), \\
    Y_D^{\mathrm{eq}} &= \frac{45 \times 6}{4 \pi^4 g_{*s}} \xi z^2 K_2(\sqrt{\xi} z), \\
    Y_{d_{R1}}^{\mathrm{eq}} &= \frac{135}{8 \pi^4} \frac{3 \zeta(3)}{g_{*s}}, \\
    Y_{q_{L1}}^{\mathrm{eq}} &= \frac{135}{8 \pi^4} \frac{6 \zeta(3)}{g_{*s}}, \\
    Y_{H}^{\mathrm{eq}} &= \frac{45}{2 \pi^4} \frac{2 \zeta(3)}{g_{*s}}.
\end{align}
Here $g_{*s}$ is the number of relativistic degrees of freedom for the entropy density. We only count the SM particles, and assume right-handed neutrinos are not produced by reheating and they do not exist at this temperature. Since $A$ and $D$ are non-relativistic at the time of $A$ and $D$ decays, we take $g_* = g_{*s} = 106.75$ as a good approximation.

In the next subsection, we will numerically solve the Boltzmann equations to get the evolution of the particle species, the baryon asymmetry and the final parameter space.

\subsection{Numerical results}
Here we show numerical results by using the formulation developed so far.

\begin{figure}[t]
    \centering
    \includegraphics[width=0.6\linewidth]{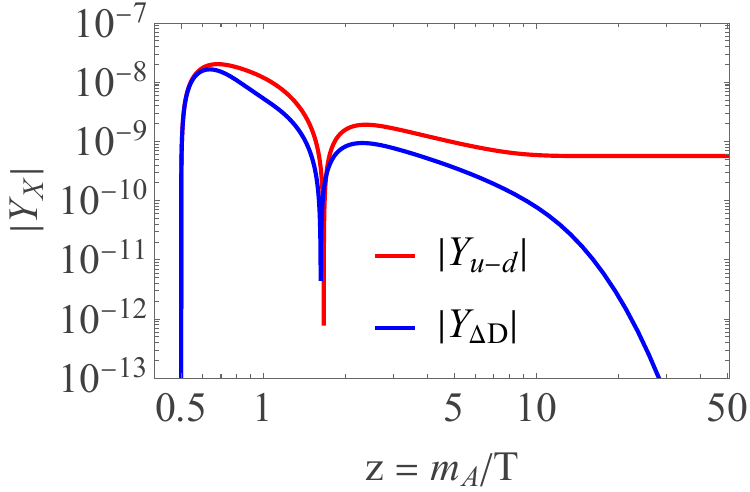}
    \caption{The evolution of $Y_{u-d}$ and $Y_{\Delta D}$. The red curve shows $|Y_{u-d}|$ and blue curve shows $|Y_{\Delta D}|$. The parameter set and the initial condition are explained in the main text.}
    \label{fig:YX}
\end{figure}
\begin{figure}[t]
    \centering
        \includegraphics[width=0.6\linewidth]{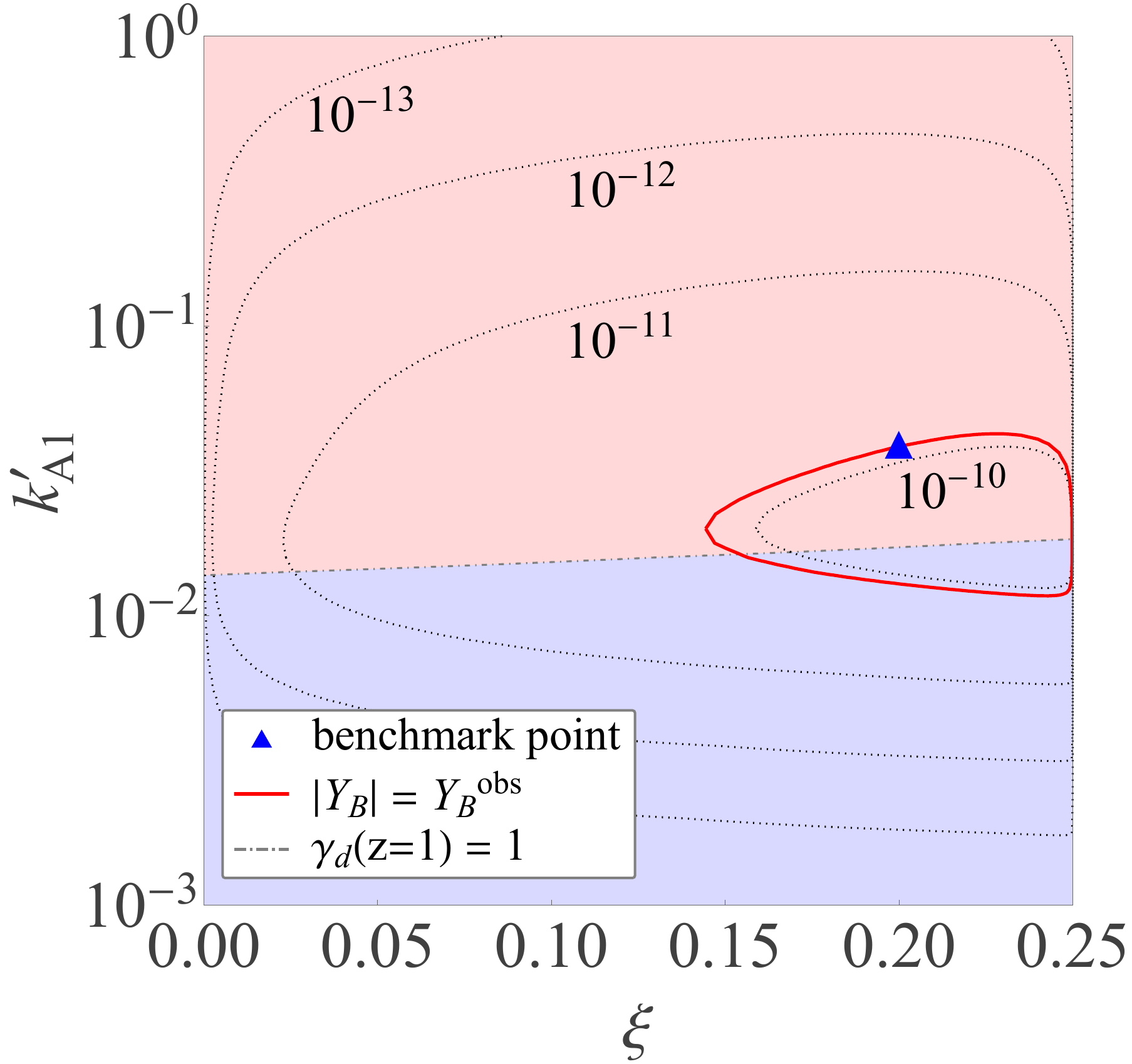}
        \caption{$Y_B$ in the $(\xi,k'_{A1})$ plane. $f_a=3 \times 10^{13} \ \mathrm{GeV}$, $m_A=3 \times 10^{12}~{\rm GeV}$, $k_A=0.1 e^{i \pi/4}$, and $y_1^\prime=0.1$. The red and blue regions show the strong and weak washout regimes, respectively. The contours of constant $Y_B=10^{-13},10^{-12},10^{-11},10^{-10}$ are shown by the gray dotted curves. The red solid curve indicates the observed BAU $Y_{B}^{\mathrm{obs}} \simeq 8.7 \times 10^{-11}$. The benchmark point in figure~\ref{fig:YX} is shown as a small blue triangle.}
        \label{fig:para_ksi_kpA}
\end{figure}

Figure \ref{fig:YX} shows the evolution of $Y_{\Delta D}$ and $Y_{u-d}$ obtained by solving eqs.~(\ref{eq:bol_eq_1}, \ref{eq:bol_eq_2}, \ref{eq:bol_eq_3}).
As an example, we take $f_a = 3 \times 10^{13}~{\rm GeV}$, $m_A=3 \times 10^{12}~{\rm GeV}$, $\xi=0.2$, $k_{A}=0.1 e^{i \pi/4}$, $k_{A1}^{\prime}=0.04$, and $y'_1=0.1$.
We assume instantaneous reheating and the reheating temperature $T_{\rm RH} = 2m_A = 6 \times 10^{12}~{\rm GeV}$. Then, we take an initial condition as $Y_A = Y_{\Delta D} = Y_{u-d}=0$ at $z=0.5$.
In this parameter set, $A$ and $D$ are quickly thermalized once because of the large interaction rate $\gamma_d(z=1) \sim 5$ and the large rate of strong interaction.
The decays and inverse decays of $A$ give nonzero $Y_{u-d} \sim Y_{\Delta D}$ at the first stage. Subsequently, $D$ decays and this decay does not give $u-d$ number in our setup.

%
At $z \sim 10$, the washout processes are frozen out, and $Y_{u-d}$ is frozen in.
Finally, we obtain a nonzero asymmetry $Y_{u-d} \simeq -5.7 \times 10^{-10}$. 

\begin{figure}[t]
    \centering
    \begin{subfigure}[t]{0.49\linewidth}
        \includegraphics[width=\linewidth]{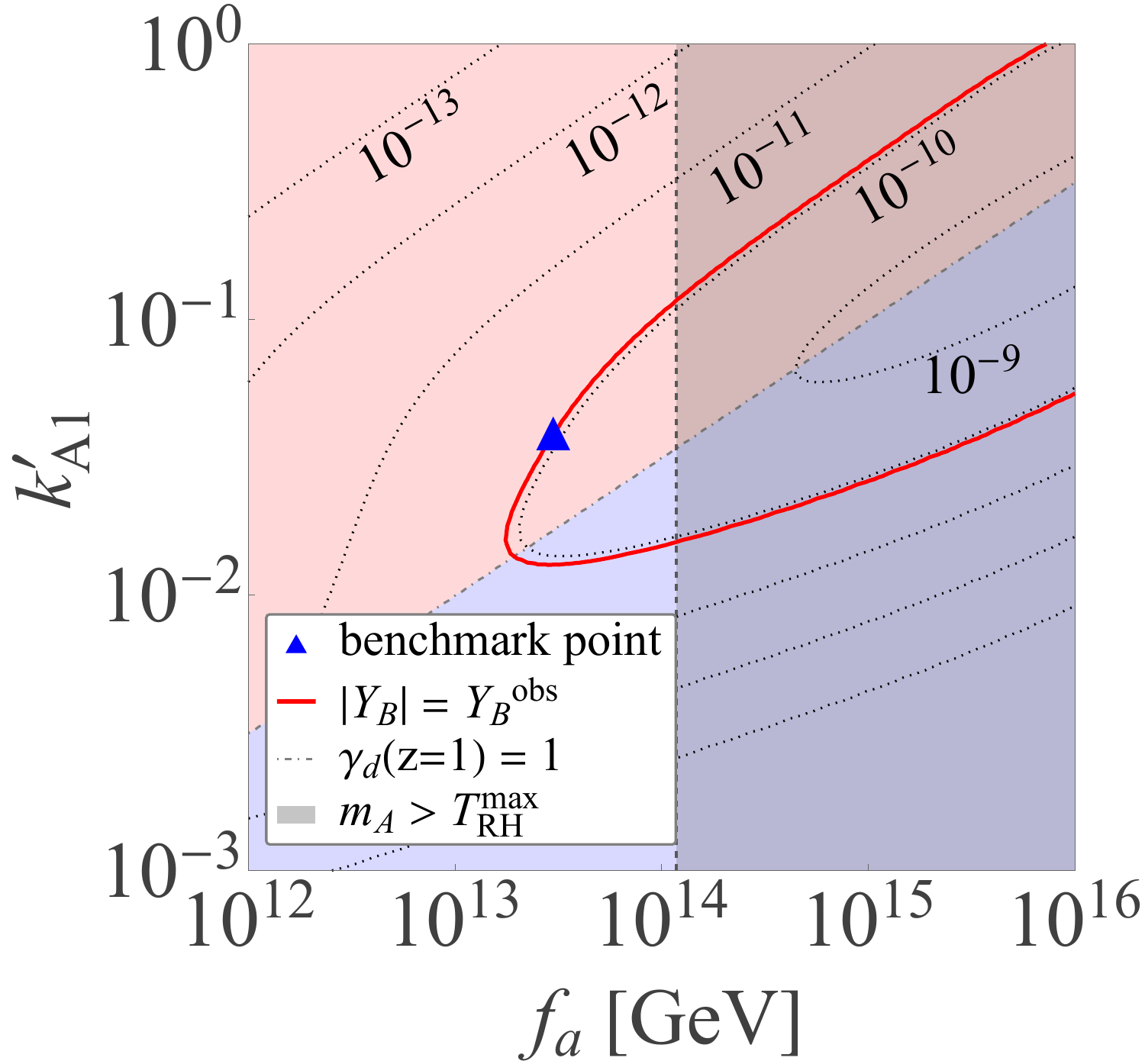}
        \caption{$\xi=0.2$.}
        \label{fig:para}
    \end{subfigure}
    \hfill
    \begin{subfigure}[t]{0.49\linewidth}
        \includegraphics[width=\linewidth]{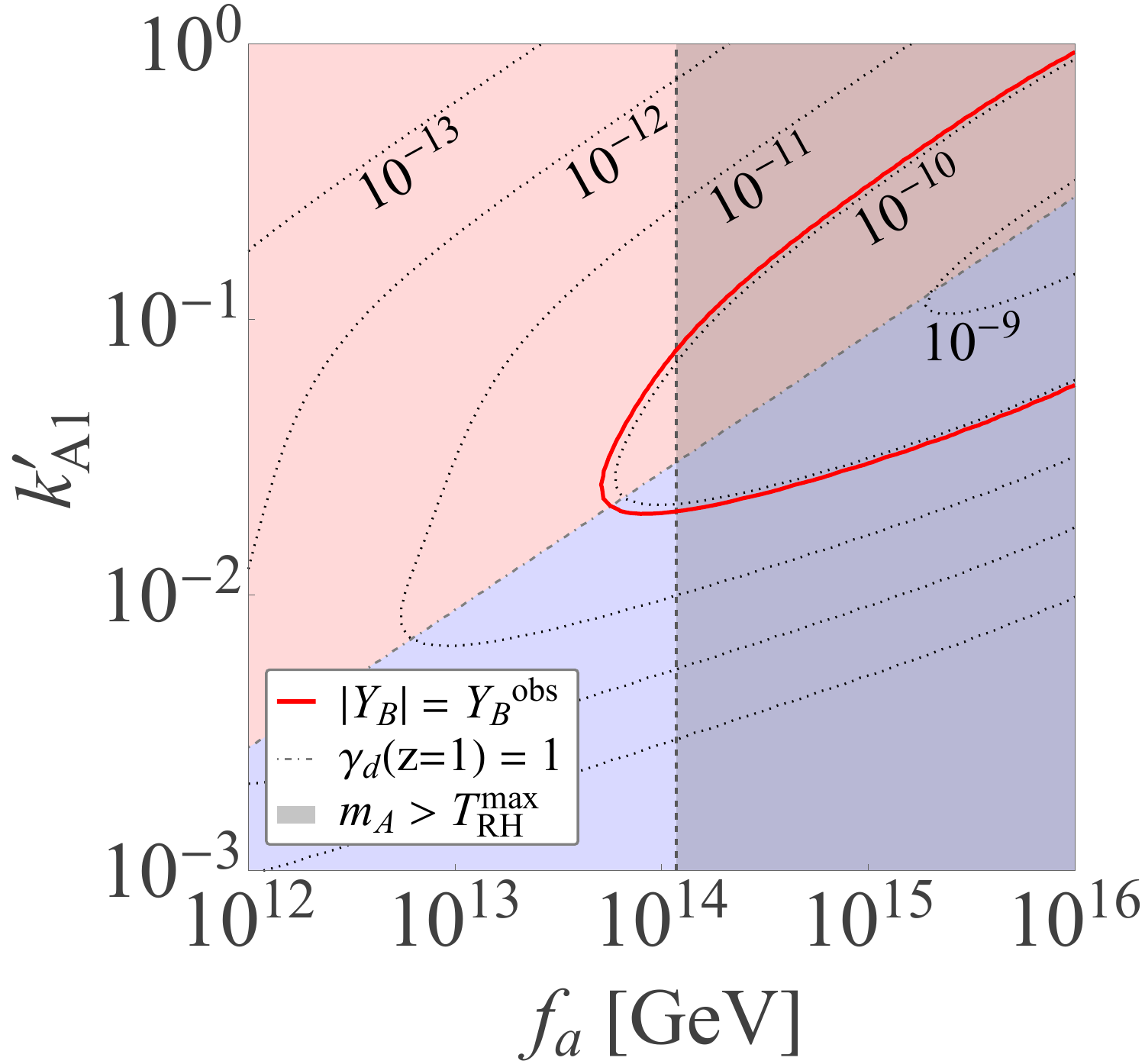}
        \caption{$\xi=0.1$.}
        \label{fig:para_fa_kpA_xi0.1}
    \end{subfigure}
    \hfill~\\[5mm]
     \begin{subfigure}[t]{0.49\linewidth}
        \includegraphics[width=\linewidth]{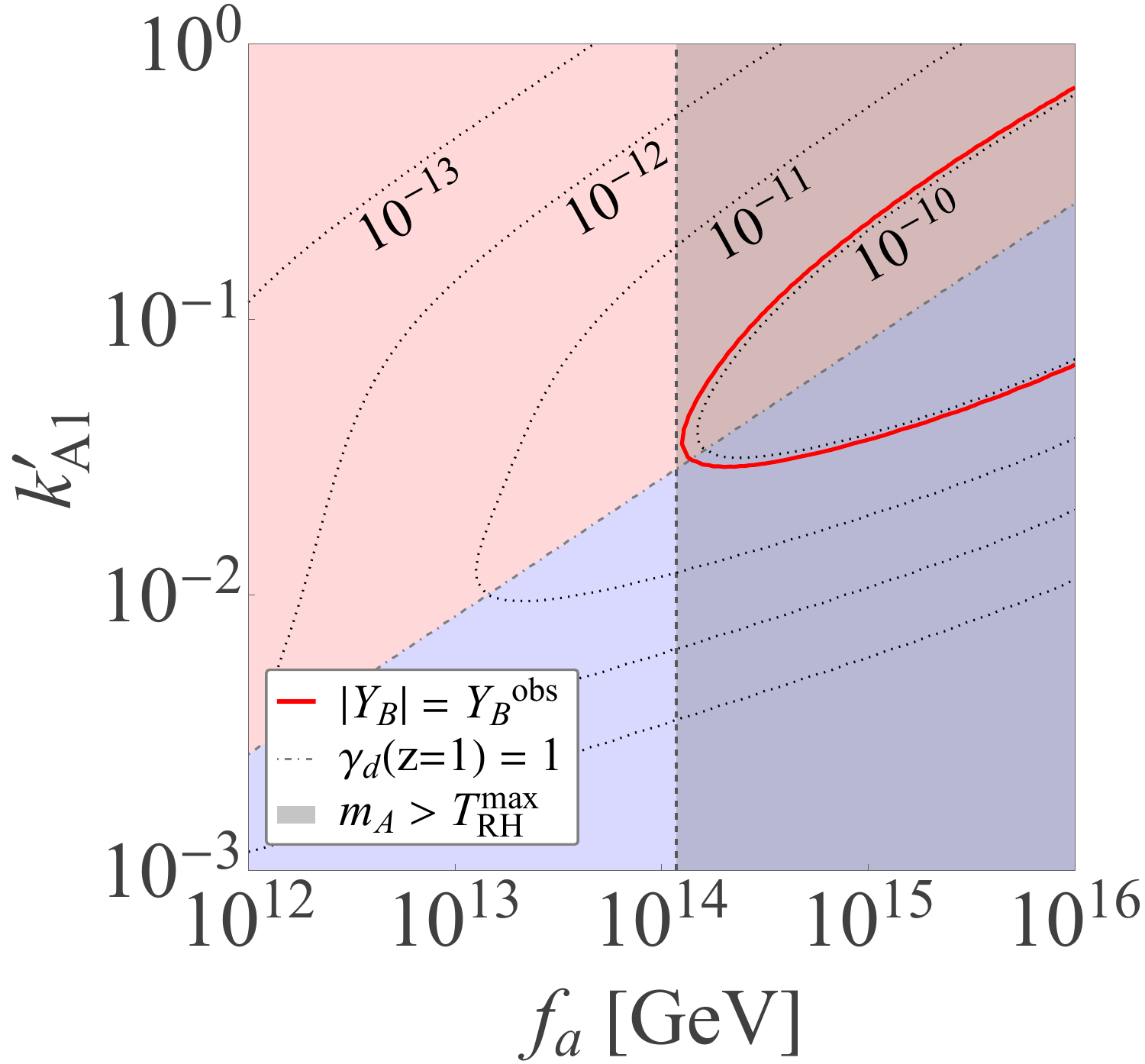}
        \caption{$\xi=0.05$.}
        \label{fig:para_fa_kpA_xi0.05}
    \end{subfigure}
    \caption{$Y_B$ in the $(f_a,k'_{A1})$ plane, with fixed $m_A=f_a/10$, $k_A=0.1 e^{i \pi/4}$, and $y_1^\prime=0.1$.  We take $\xi=0.2$ (a), $0.1$ (b), and $0.05$ (c). The red solid curve shows a contour for the observed BAU, and the gray dotted curves show the contours of constant $Y_B =  10^{-13},~10^{-12},~10^{-11},~10^{-10}$ (and $10^{-9}$ where shown). The red and blue regions indicate the strong and weak washout regions, respectively. The gray band indicates the excluded region $m_A > T_{\mathrm{RH}}^{\mathrm{max}}$, the boundary of which is $f_a \simeq 1.17 \times 10^{14} \ \mathrm{GeV}$. The benchmark point in figure \ref{fig:YX} is shown as a small blue triangle.}
    \label{fig:paras}
\end{figure}
Next we evaluate the baryon asymmetry in the Universe.
At $T\sim M_1 \sim 10^8~{\rm GeV}$, $B-L$ violating interaction becomes active and nonzero $Y_{u-d}$ induces nonzero $Y_{B-L}$ at equilibrium as shown in eq.~\eqref{eq:B from u-d}.
Figures~\ref{fig:para_ksi_kpA} and \ref{fig:paras} show the numerical analysis on $Y_B$ in the $(\xi, k'_{A1})$ plane and the $(f_a,k^\prime_{A1})$ plane. Again, we assume instantaneous reheating and $T_{\rm RH} = 2m_A$, and take an initial condition as $Y_A = Y_{\Delta D} = Y_{u-d}=0$ at $z=0.5$. The contours corresponding to different values of BAU are represented by dotted curves. The red solid curves stand for the viable region where BAU has the observed value $Y_B=8.7 \times 10^{-11}$ \cite{Planck:2018vyg, SPT-3G:2025bzu}. The red background shows the strong-washout region $\gamma_d(z=1)>1$, while the blue background shows the weak-washout region $\gamma_d(z=1)<1$.

In figure~\ref{fig:para_ksi_kpA}, we take $f_a= 3 \times 10^{13} \ \mathrm{GeV}, m_A = 3 \times 10^{12}~{\rm GeV}$, $k_{A}=0.1 e^{i \pi/4}$, $y'_1=0.1$.
The observed $Y_B$ can be obtained in a region with $0.15 \lesssim \xi \lesssim 0.25$ and $0.01 \lesssim k'_{A1} \lesssim 0.04$.
The lower bound on $\xi$ arises from the reduction of the CP asymmetry at small $\xi$, see eq.~\eqref{eq:CP_Asym}. 
Note that $\xi < 1/4$ should be satisfied to obtain nonzero CP asymmetry in the decay of $A$ as we can read from eq.~\eqref{eq:CP_Asym}.
%
The boundary $\gamma_d(z=1)=1$ between strong and weak washout regions increases mildly with increasing $\xi$, because $\gamma_d(z=1) \propto (1-\xi)^2$, see eq.~\eqref{eq:Gammad}. Therefore, to compensate the phase-space reduction of the channel $A \to \bar{D}d, D \bar{d}$ in the strong washout regime, a larger $k_{A1}^\prime$ is required.

Figures~\ref{fig:para},~\ref{fig:para_fa_kpA_xi0.1}, and~\ref{fig:para_fa_kpA_xi0.05} show the numerical value of $Y_B$ in the $(f_a,k_{A1}^{\prime})$ plane, where we fix $m_A=f_a/10$, $k_A=0.1 e^{i \pi/4}$,  $y_1^\prime=0.1$, while taking $\xi=0.2,~0.1$, and $0.05$, respectively. For a fixed $\xi$, the interaction rate $\gamma_d(z=1)$ behaves as $\propto k_{A1}^{\prime 2}/f_a$, see eqs.~\eqref{eq:Gammad} and~\eqref{eq:gammad}, producing a linear boundary line between the strong and weak washout regions on the log-log plane.
In our scenario, $m_A$ should be smaller than the reheating temperature $T_{\rm RH}$ as discussed in the next section. The excluded region is represented by the gray bands, which indicate $m_A > T_{\mathrm{RH}}^{\mathrm{max}}$ corresponding to $f_a> 1.17 \times 10^{14} \ \mathrm{GeV}$, where $T_{\rm RH}^{\rm max}$ is the maximal temperature to avoid cosmological constraints, which will be discussed in the next section. 
We use \(T_{\rm RH}=2m_A\) as a reference value to calculate the baryon asymmetry. In the region where \(m_A<T_{\rm RH}^{\rm max}<2m_A\), a lower reheating temperature is required to satisfy the cosmological constraint. The final baryon asymmetry is largely insensitive to this choice in the strong washout regime, while a mild dependence on the reheating temperature remains in the weak washout regime.
Since the maximal reheating temperature eq.~\eqref{eq:TRHmax} is independent of $\xi$, the boundary of the gray excluded region remains fixed at $f_a \simeq 1.17 \times 10^{14} \ \mathrm{GeV}$ in figures~\ref{fig:para}--\ref{fig:para_fa_kpA_xi0.05}. Comparison of figures~\ref{fig:para}--\ref{fig:para_fa_kpA_xi0.05} shows the decisive role of $\xi$ in opening the allowed window. When $\xi$ decreases from $0.2$ to $0.05$, the reduction of the CP asymmetry pushes the entire contour plots rightward towards larger $f_a$. Since the reheating boundary is fixed, the allowed region gradually narrows as $\xi$ decreases. As shown in figure~\ref{fig:para_fa_kpA_xi0.05} at $\xi=0.05$, the red curve of $Y_B^{\mathrm{obs}}$ lies entirely in the excluded region, indicating that the allowed parameter space is completely closed.

In summary, we can see that the present model can explain the observed BAU with $10^{13}~{\rm GeV} \lesssim f_a \lesssim 10^{14}~{\rm GeV}$ and $10^{-2} \lesssim k'_{A1} \lesssim 10^{-1}$. Specifically, successful baryogenesis compatible with the reheating constraint requires $0.05 \lesssim \xi \lesssim 0.25$.

\section{Axion cosmology}\label{sec:cosmology}
From the discussion in the previous section, the observed baryon asymmetry in the Universe can be obtained for $m_A \gtrsim 10^{12}~{\rm GeV}$. Since $A$ is a pseudo NG boson, it is natural to assume that $f_a$ is higher than $m_A$. Here we assume $f_a \sim 10^{13}$--$10^{14}~{\rm GeV}$ and discuss cosmological aspects of our scenario.

The QCD axion is a good candidate for dark matter, and it can be produced from the misalignment mechanism \cite{Preskill:1982cy, Abbott:1982af, Dine:1982ah}. The contribution from this mechanism to the relic abundance today is \cite{Borsanyi:2016ksw,Agrawal:2021dbo}
\begin{align}
    \Omega_a h^2 \simeq 0.12 \theta_i^2 \left( \frac{f_a}{9 \times 10^{11}~{\rm GeV}} \right)^{1.165}, \label{eq:omegah2}
\end{align}
where $\theta_i$ is the initial misalignment angle. The observed dark matter abundance can be explained by $\theta_i \sim 10^{-1}$.
Thus, our scenario can also explain the dark matter without severe tuning of $\theta_i$.
The axion dark matter with $f_a \sim 10^{13}$--$10^{14}~{\rm GeV}$ could be probed by future haloscope experiments such as the DMRadio experiment \cite{DMRadio:2022jfv, DMRadio:2023igr, Ankel:2026zrv} and the FLASH experiment \cite{Alesini:2023qed}.

In addition to the misalignment mechanism, the axion can also be produced from axionic strings if they form after inflation. This component overcloses the Universe if $f_a \gtrsim 10^{10}$--$10^{11}~{\rm GeV}$ \cite{Saikawa:2024bta,Benabou:2024msj}. Thus, to avoid the overclosure by the axion from strings, we assume the reheating temperature $T_{\rm RH}$ is sufficiently low, e.g., $T_{\rm RH} \lesssim f_a$, and the PQ symmetry is already broken at the end of inflation and never restored.
If the PQ symmetry is already broken during inflation, the axion isocurvature perturbation can be produced during inflation. From the constraint from the Planck observation
\cite{Planck:2018jri, DiLuzio:2020wdo}, the Hubble rate during inflation is constrained as 
\begin{align}
    H_I \lesssim 0.9 \times 10^7~{\rm GeV} \times \left( \frac{\Omega_a h^2}{0.12} \right)^{-1} \left( \frac{\theta_i}{\pi} \right) \left( \frac{f_a}{10^{11}~{\rm GeV}}\right). \label{eq:bound on HI}
\end{align}
Assuming the instantaneous decay of the inflaton, from eq.~\eqref{eq:omegah2} and eq.~\eqref{eq:bound on HI}, we obtain the upper bound on the reheating temperature as
\begin{align}
    T_{\rm RH} < T_{\rm RH}^{\rm max} \equiv 7.0 \times 10^{12}~{\rm GeV} \times \left(\frac{\Omega_a h^2}{0.12} \right)^{-1/4} \left( \frac{f_a}{10^{13}~{\rm GeV}}\right)^{0.21} \left( \frac{g_*}{106.75} \right)^{-1/4}. \label{eq:TRHmax}
\end{align}
To generate the baryon asymmetry from the scenario discussed in the previous section, $A$ should be thermally produced and $T_{\rm RH}$ should be higher than $m_A$. Thus, to realize both the baryon asymmetry and a consistent cosmological history with the axion dark matter, $m_A$ should be of the order of $10^{12}~{\rm GeV}$ and cannot be higher than $10^{13}~{\rm GeV}$. The excluded region corresponding to $m_A > T_{\mathrm{RH}}^{\mathrm{max}}$ is illustrated by the gray band in figures~\ref{fig:para}--\ref{fig:para_fa_kpA_xi0.05}.

The QCD axion can also be thermally produced from scattering processes such as $D g \to D a$ and $\bar{D} D \to g a$ when $m_D \lesssim T \lesssim 3 \times 10^{16}~{\rm GeV} \times (m_D/f_a)^2$ is satisfied \cite{DiLuzio:2020wdo}. In the scenario discussed in the previous section, we have assumed that $T_{\rm RH} > m_A > m_D$, and this means the axion is thermalized
once at $T \sim m_D$, then it decouples at $T \lesssim m_D$ due to Boltzmann suppression and behaves as dark radiation.
In the regions with $m_A < T_{\rm RH}^{\rm max}$ in figure \ref{fig:paras}, we find $T_{\rm RH}^{\rm max} \lesssim 3 \times 10^{16}~{\rm GeV} \times (m_D/f_a)^2$ is satisfied. Hence, the QCD axion is thermalized once.
Since the QCD axion decouples when the temperature is much higher than the EW breaking scale, the axion contributes to $\Delta N_{\rm eff} \simeq 0.027$, see, e.g., ref.~\cite{DiLuzio:2020wdo}. Although this contribution is smaller than the current upper bound $0.107$ \cite{Goldstein:2026iuu},
the CMB-HD survey is expected to reach a sensitivity of $ \sigma(N_{\rm eff}) = 0.0154$, where $\sigma$ is the projected $1\sigma$ uncertainty \cite{CMB-HD:2022bsz,MacInnis:2023vif,MacInnis:2026bct}. Thus, thermally produced axions could be probed in the future.

\section{Conclusion}\label{sec:conclusion}
In this paper, we have presented a simple model that combines the QCD axion with wash-in leptogenesis. The model contains PQ scalar fields and a single flavor of down-type KSVZ fermion. The decays of heavy particles in the PQ sector, $A$ and $D$, generate flavor-dependent asymmetries among the SM quarks. These asymmetries can provide the initial charge required for wash-in leptogenesis.
As shown in section~\ref{sec:wash-in leptogenesis}, the model can reproduce the observed baryon asymmetry for $m_A \gtrsim 10^{12}~{\rm GeV}$ and $M_1 \sim 10^8~{\rm GeV}$.
In the scenario considered here, the CP-asymmetric decays of \(A\) generate a nonzero \(u-d\) charge, which is preserved by the subsequent decays of \(D\).
This charge is conserved at high temperatures because the small Yukawa couplings of the up and down quarks keep the corresponding interactions out of equilibrium.
The resulting chemical potentials shift the equilibrium value of $B-L$ away from zero once a right-handed neutrino couples to the SM particles.
The lightest right-handed neutrino decouples before the up- and down-quark Yukawa interactions come into equilibrium, allowing the $B-L$ asymmetry to survive to the present day.
This scenario can be readily generalized.
If the PQ-breaking sector couples to second- or third-generation quarks, the same mechanism can generate asymmetries in those flavors.
We can also generate asymmetries in up-type SM quarks by replacing the down-type KSVZ fermion with an up-type one.
For $f_a \sim 10^{13}$--$10^{14}~{\rm GeV}$ and $\theta_i \sim 10^{-1}$, QCD axions produced via the misalignment mechanism can account for the observed dark matter abundance.
Future experiments such as DMRadio~\cite{DMRadio:2022jfv,DMRadio:2023igr,Ankel:2026zrv} and FLASH~\cite{Alesini:2023qed} could probe this axion dark matter.
The scattering of $D$ also thermally produces the QCD axion, and the future CMB-HD survey~\cite{CMB-HD:2022bsz,MacInnis:2023vif,MacInnis:2026bct} could also probe this component.

\section*{Acknowledgements}
We draw Feynman diagrams using \texttt{TikZ-Feynhand} \cite{Dohse:2018vqo} and \texttt{TikZ-Feynman} \cite{Ellis:2016jkw}.
The work of RS is supported in part by JSPS KAKENHI Grant Numbers~23K03415, 24H02236, and 24H02244. The work of ST is supported by JST SPRING, Grant Number JPMJSP2132.
The authors used AI-assisted tools, ChatGPT, Claude, and Gemini, to discuss physics, search the literature, check numerical results, and review and improve the manuscript. All suggestions from these tools were critically reviewed by the authors, who take full responsibility for the content of this paper.

\appendix
\section{Details of $A$ decay}\label{sec:A decay}
In this appendix, we discuss the details of the decay of the pseudoscalar $A$. The relevant interaction terms are given in eq.~\eqref{eq:interaction in mass basis}. We assume the scalar mass spectrum has a hierarchy such that $m_A \ll m_s, m_S$.

\subsection{$A \to \bar D d_i,~D \bar d_i$}\label{sec:A to Dd}
First, we discuss the amplitude for $A \to \bar D d_i,~D\bar d_i$. The decay amplitude at tree level is given as
\begin{align}
    i{\cal M}_{\rm tree} (A \to \bar D d) = \bar u(p_d) (k'_{Ai} P_L) v(p_D). \label{eq:A to Dd tree}
\end{align}
The dominant contribution to $A \to \bar D d_i,~D \bar d_i$ at one-loop level comes from a diagram shown in figure \ref{fig:A decay one-loop}, whose amplitude is
\begin{align}
    & i{\cal M}_{{\rm fig}.\ref{fig:A decay one-loop}}(A \to \bar D d_i) \nonumber\\
    =&
    \int \frac{d^4 q}{(2\pi)^4}
    \frac{i}{q^2-m_A^2}
    \bar u(p_d)
    (k'_{Ai} P_L)
    \frac{i(\slashed{q} + \slashed{p}_d + m_D)}{(q + p_d)^2 - m_D^2} \nonumber\\
    &   \qquad\qquad\qquad\qquad
    (k_A P_L - k_A^* P_R)
    \frac{i(\slashed{q} - \slashed{p}_D + m_D)}{(q - p_D)^2 - m_D^2}
    (k_A P_L - k_A^* P_R)
    v(p_D) \nonumber\\
    =& k'_{Ai} \bar u(p_d) P_L v(p_D) \nonumber\\
    &\quad \times \frac{1}{16\pi^2} \left[ (k_A^2 - |k_A|^2) m_D^2 C_0 - (2|k_A|^2 - k_A^{*2})m_D^2 C_2 - |k_A|^2 (m_A^2 C_0 + B_0) \right], \label{eq:A to Dd oneloop}
\end{align}
where $B_0$, $C_0$, and $C_2$ are Passarino-Veltman functions defined in appendix \ref{sec:loopfunctions}.

For $m_A > 2 m_D$, CP asymmetry is expressed from eqs.~\eqref{eq:A to Dd tree} and \eqref{eq:A to Dd oneloop} as follows:
\begin{align}
    \frac{\Gamma(A\to\bar D d_i) - \Gamma(A\to D \bar d_i)}{\Gamma(A\to\bar D d_i) + \Gamma(A\to D \bar d_i)}
    &=
    -\frac{{\rm Im}(k_A^2)}{8\pi^2} m_D^2 {\rm Im}\left[ C_0 - C_2\right] \nonumber\\
    &= \frac{{\rm Im}(k_A^2)}{8\pi} \frac{\xi\sqrt{1-4\xi}}{1-\xi} \theta\left(\frac{1}{4}-\xi\right), 
\end{align}
where $\xi = m_D^2/m_A^2$. This holds for $i=1,2,3$.

\subsection{$A\to 3a$} \label{sec:A_to_3a}
Next, we discuss the amplitude for $A \to 3a$. It is convenient to parametrize $\Phi_1$ and $\Phi_2$ as
\begin{align}
    \Phi_1 = \frac{v_1+h_1}{\sqrt 2} \exp\left( \frac{ia_1}{v_1} \right), \qquad
    \Phi_2 = \frac{v_2+h_2}{\sqrt 2} \exp\left( \frac{ia_2}{v_2} \right).
\end{align}
We obtain the following interaction term in the Lagrangian:
\begin{align}
    {\cal L} \ni \frac{1}{2} \left(1+\frac{h_1}{v_1}\right)^2 (\partial_\mu a_1) (\partial^\mu a_1) + \frac{1}{2} \left(1+\frac{h_2}{v_2}\right)^2 (\partial_\mu a_2) (\partial^\mu a_2).
\end{align}
Then, the amplitude for $A(p) \to a(k_1) + a(k_2) + a(k_3)$ is given as
\begin{align}
    {\cal M}
    =
    \frac{4 \sin(\alpha-\beta)\cos(\alpha-\beta)}{f_a^2} \times \left[ \frac{(pk_1)(k_2k_3)}{(p-k_1)^2 - m_s^2} + \frac{(pk_2)(k_3k_1)}{(p-k_2)^2 - m_s^2} + \frac{(pk_3)(k_1k_2)}{(p-k_3)^2 - m_s^2} \right] - (s\to S).
\end{align}
Note that $f_a$ can be written by $v_1$ and $v_2$ as $f_a = \sqrt{v_1^2+v_2^2}$.
For $m_s, m_S \gg m_A$, we obtain
\begin{align}
    \Gamma = \frac{m_A^9}{46080 \pi^3 f_a^4} \left( \frac{1}{m_s^2} - \frac{1}{m_S^2}\right)^2 \sin^2(2\alpha-2\beta).
\end{align}

\section{Loop functions}\label{sec:loopfunctions}
In this appendix, we summarize the loop functions used in the analysis of appendix \ref{sec:A to Dd}.
We define the following Passarino-Veltman functions \cite{Passarino:1978jh}:
\begin{align}
    \left( \frac{i}{16\pi^2}\right)^{-1} \int \frac{d^4 q}{(2\pi)^4} \frac{1}{[(q + p_d)^2 - m_D^2][(q - p_D)^2 - m_D^2]} &\equiv B_0, \\ 
    \left( \frac{i}{16\pi^2}\right)^{-1} \int \frac{d^4 q}{(2\pi)^4} \frac{1}{(q^2-m_A^2)[(q + p_d)^2 - m_D^2][(q - p_D)^2 - m_D^2]} &\equiv C_0, \\ 
    \left( \frac{i}{16\pi^2}\right)^{-1} \int \frac{d^4 q}{(2\pi)^4} \frac{q^\mu}{(q^2-m_A^2)[(q + p_d)^2 - m_D^2][(q - p_D)^2 - m_D^2]} &\equiv C_1 p_d^\mu - C_2 p_D^\mu.
\end{align}
Our convention is the same as \texttt{LoopTools} \cite{Hahn:1998yk}.
We also find
\begin{align}
    \left( \frac{i}{16\pi^2}\right)^{-1} \int \frac{d^4 q}{(2\pi)^4} \frac{q^2}{(q^2-m_A^2)[(q + p_d)^2 - m_D^2][(q - p_D)^2 - m_D^2]} &= m_A^2 C_0 + B_0.
\end{align}
The following loop integral is relevant for CP asymmetry in $A \to \bar D d_i,~D\bar d_i$:
\begin{align}
    &m_D^2 {\rm Im}(C_0 - C_2) \nonumber\\
    =& -{\rm Im}\int_0^1 dx \int_0^{1-x} dy \frac{m_D^2(1+y)}{(x+y)m_D^2 + (1-x-y)m_A^2 - x y m_A^2 - y(1-x-y)m_D^2 - i\epsilon} \nonumber\\
    =& -\frac{\pi\xi}{1-\xi} \sqrt{1-4\xi} \,\theta\left(\frac{1}{4}-\xi\right),
\end{align}
where $\xi \equiv m_D^2 / m_A^2$.

\section{Chemical equilibrium and spectator effects}
\label{sec:spectator effect}

In this appendix, we derive the chemical equilibrium relation
given in eq.~\eqref{eq:chemical equilibrium}.
Our derivation follows the conserved-charge approach
discussed in
refs.~\cite{Cohen:1992yh,Antaramian:1993nt,
Weinberg:2008zzc,Fukuda:2014xqa,Fong:2015vna}.

Consider a system of $N$ matter fields with $M$ conserved charges.
For each particle species $i$, let $Y_i$ denote the asymmetry yield
and $\mu_i$ the chemical potential.
We collect these quantities into the column vectors
\begin{align}
    \vec Y = (Y_1, Y_2, \cdots, Y_N)^T
\end{align}
and
\begin{align}
    \vec\mu = (\mu_1, \mu_2, \cdots, \mu_N)^T.
\end{align}
As in eq.~\eqref{eq:chi matrix}, we define the $N\times N$
diagonal matrix
\begin{align}
    \chi = {\rm diag}(g_1 \zeta_1, g_2 \zeta_2, \cdots, g_N \zeta_N),
\end{align}
where $g_i$ is the number of degrees of freedom of species $i$,
and $\zeta_i$ is $1$ for fermions and $2$ for bosons.
The asymmetry yields are then related to the chemical potentials by
\begin{align}
    \vec Y = \frac{T^2}{6s} \chi \vec \mu. \label{eq:Y from mu}
\end{align}

We denote the column vector of conserved charge yields by
\begin{align}
    \vec Y_C = (Y_{C_1}, Y_{C_2}, \cdots, Y_{C_M})^T.
\end{align}
As in eq.~\eqref{eq:Q matrix}, we define the charge matrix $Q$ whose rows correspond to the conserved charges and the columns
to the particle species. Explicitly,
\begin{align}
    Q = \left(\begin{array}{ccc}
        Q_{11} & \cdots & Q_{1N} \\
        \vdots & \ddots & \vdots \\
        Q_{M1} & \cdots & Q_{MN} \\
    \end{array}\right),
\end{align}
where $Q_{ij}$ is the $C_i$ charge carried by species $j$.
The two yield vectors are therefore related by
\begin{align}
    \vec Y_C = Q \vec Y. \label{eq:Yc from Y}
\end{align}

In chemical equilibrium, the chemical potential of each species
is a linear combination of the charges it carries.
Introducing a vector $\vec\lambda$ of Lagrange multipliers,
one for each conserved charge, we can write
\begin{align}
    \vec\mu = Q^T \vec \lambda. \label{eq:mu from lambda}
\end{align}
The components of $\vec\lambda$ can be interpreted as the chemical
potentials conjugate to the conserved charges
(see, e.g., section~3.3 of ref.~\cite{Weinberg:2008zzc}).
Eliminating $\vec\mu$ and $\vec\lambda$ from
eqs.~\eqref{eq:Y from mu}, \eqref{eq:Yc from Y},
and \eqref{eq:mu from lambda} gives
\begin{align}
    \vec Y = \chi Q^T (Q \chi Q^T)^{-1} \vec Y_C.
    \label{eq:solution Y}
\end{align}
This result is equivalent to eq.~(3.3.16) of
ref.~\cite{Weinberg:2008zzc},
eq.~(2) of ref.~\cite{Fukuda:2014xqa},
and eq.~(7) of ref.~\cite{Fong:2015vna}.

We now show how this formulation relates to eq.~(S32)
of ref.~\cite{Domcke:2020quw}.
We write the vectors $\bm{n}^I$ and $\bm{n}^C \circ \bm{g}$
of that reference as row vectors.
The latter form the rows of $Q\chi$ in our notation.
The vector $\bm\mu$ corresponds to $\vec\mu$, and the quantities
$\mu_C$ are the components of $(6s/T^2)\vec Y_C$.
With these identifications, eq.~(S32) splits into two sets of equations,
\begin{align}
    \bm{n}^I \vec \mu &= 0, \label{eq:S32 1}\\
    Q\chi \vec \mu &= \frac{6s}{T^2} \vec Y_C. \label{eq:S32 2}
\end{align}
Substituting eq.~\eqref{eq:Y from mu} into eq.~\eqref{eq:Yc from Y}
gives eq.~\eqref{eq:S32 2}.
The general solution of eq.~\eqref{eq:S32 1} is
\begin{align}
    \vec\mu = Q^T \vec \lambda,
\end{align}
which reproduces eq.~\eqref{eq:mu from lambda}.
Thus, eqs.~\eqref{eq:Y from mu}, \eqref{eq:Yc from Y},
and \eqref{eq:mu from lambda} are equivalent to eq.~(S32)
of ref.~\cite{Domcke:2020quw}.

\bibliography{ref}

@article{Jackiw:1976pf,
    author = "Jackiw, R. and Rebbi, C.",
    editor = "Taylor, J. C.",
    title = "{Vacuum Periodicity in a Yang-Mills Quantum Theory}",
    reportNumber = "MIT-CTP-548",
    doi = "10.1103/PhysRevLett.37.172",
    journal = "Phys. Rev. Lett.",
    volume = "37",
    pages = "172--175",
    year = "1976"
}

@article{Callan:1976je,
    author = "Callan, Jr., Curtis G. and Dashen, R. F. and Gross, David J.",
    editor = "Taylor, J. C.",
    title = "{The Structure of the Gauge Theory Vacuum}",
    reportNumber = "COO-2220-75",
    doi = "10.1016/0370-2693(76)90277-X",
    journal = "Phys. Lett. B",
    volume = "63",
    pages = "334--340",
    year = "1976"
}

@article{Peccei:1977ur,
    author = "Peccei, R. D. and Quinn, Helen R.",
    title = "{Constraints Imposed by CP Conservation in the Presence of Instantons}",
    reportNumber = "ITP-572-STANFORD",
    doi = "10.1103/PhysRevD.16.1791",
    journal = "Phys. Rev. D",
    volume = "16",
    pages = "1791--1797",
    year = "1977"
}

@article{Peccei:1977hh,
    author = "Peccei, R. D. and Quinn, Helen R.",
    title = "{CP Conservation in the Presence of Instantons}",
    reportNumber = "ITP-568-STANFORD",
    doi = "10.1103/PhysRevLett.38.1440",
    journal = "Phys. Rev. Lett.",
    volume = "38",
    pages = "1440--1443",
    year = "1977"
}

@article{Weinberg:1977ma,
    author = "Weinberg, Steven",
    title = "{A New Light Boson?}",
    reportNumber = "HUTP-77/A074",
    doi = "10.1103/PhysRevLett.40.223",
    journal = "Phys. Rev. Lett.",
    volume = "40",
    pages = "223--226",
    year = "1978"
}

@article{Wilczek:1977pj,
    author = "Wilczek, Frank",
    title = "{Problem of Strong  $P$  and  $T$  Invariance in the Presence of Instantons}",
    reportNumber = "Print-77-0939 (COLUMBIA)",
    doi = "10.1103/PhysRevLett.40.279",
    journal = "Phys. Rev. Lett.",
    volume = "40",
    pages = "279--282",
    year = "1978"
}

@article{Vafa:1984xg,
    author = "Vafa, Cumrun and Witten, Edward",
    title = "{Parity Conservation in QCD}",
    reportNumber = "Print-84-0549 (PRINCETON)",
    doi = "10.1103/PhysRevLett.53.535",
    journal = "Phys. Rev. Lett.",
    volume = "53",
    pages = "535",
    year = "1984"
}

@article{Georgi:1986kr,
    author = "Georgi, Howard and Randall, Lisa",
    title = "{Flavor Conserving CP Violation in Invisible Axion Models}",
    reportNumber = "HUTP-86/A025",
    doi = "10.1016/0550-3213(86)90022-2",
    journal = "Nucl. Phys. B",
    volume = "276",
    pages = "241--252",
    year = "1986"
}

@article{Abel:2020pzs,
    author = "Abel, C. and others",
    title = "{Measurement of the Permanent Electric Dipole Moment of the Neutron}",
    eprint = "2001.11966",
    archivePrefix = "arXiv",
    primaryClass = "hep-ex",
    doi = "10.1103/PhysRevLett.124.081803",
    journal = "Phys. Rev. Lett.",
    volume = "124",
    number = "8",
    pages = "081803",
    year = "2020"
}

@article{Domcke:2020quw,
    author = "Domcke, Valerie and Kamada, Kohei and Mukaida, Kyohei and Schmitz, Kai and Yamada, Masaki",
    title = "{Wash-In Leptogenesis}",
    eprint = "2011.09347",
    archivePrefix = "arXiv",
    primaryClass = "hep-ph",
    reportNumber = "CERN-TH-2020-196, RESCEU-22/20, DESY-20-202, TU-1112",
    doi = "10.1103/PhysRevLett.126.201802",
    journal = "Phys. Rev. Lett.",
    volume = "126",
    number = "20",
    pages = "201802",
    year = "2021"
}

@article{Mukaida:2024eqi,
    author = "Mukaida, Kyohei and Watanabe, Hidenaga and Yamada, Masaki",
    title = "{Thermal wash-in leptogenesis via heavy Higgs decay}",
    eprint = "2405.14332",
    archivePrefix = "arXiv",
    primaryClass = "hep-ph",
    reportNumber = "KEK-TH-2623, TU-1234",
    doi = "10.1088/1475-7516/2024/09/063",
    journal = "JCAP",
    volume = "09",
    pages = "063",
    year = "2024"
}

@article{SPT-3G:2025bzu,
    author = "Camphuis, E. and others",
    collaboration = "SPT-3G",
    title = "{SPT-3G D1: CMB temperature and polarization power spectra and cosmology from 2019 and 2020 observations of the SPT-3G main field}",
    eprint = "2506.20707",
    archivePrefix = "arXiv",
    primaryClass = "astro-ph.CO",
    reportNumber = "FERMILAB-PUB-25-0144-PPD",
    doi = "10.1103/7wt3-9v2y",
    journal = "Phys. Rev. D",
    volume = "113",
    number = "8",
    pages = "083504",
    year = "2026"
}

@article{Planck:2018vyg,
    author = "Aghanim, N. and others",
    collaboration = "Planck",
    title = "{Planck 2018 results. VI. Cosmological parameters}",
    eprint = "1807.06209",
    archivePrefix = "arXiv",
    primaryClass = "astro-ph.CO",
    doi = "10.1051/0004-6361/201833910",
    journal = "Astron. Astrophys.",
    volume = "641",
    pages = "A6",
    year = "2020",
    note = "[Erratum: Astron.Astrophys. 652, C4 (2021)]"
}

@article{Buchmuller:2005eh,
    author = "Buchmuller, W. and Peccei, R. D. and Yanagida, T.",
    title = "{Leptogenesis as the origin of matter}",
    eprint = "hep-ph/0502169",
    archivePrefix = "arXiv",
    reportNumber = "DESY-05-031",
    doi = "10.1146/annurev.nucl.55.090704.151558",
    journal = "Ann. Rev. Nucl. Part. Sci.",
    volume = "55",
    pages = "311--355",
    year = "2005"
}

@article{Turner:1983anb,
    author = "Turner, Michael S.",
    editor = "Weinberg, S.",
    title = "{Cosmology and Particle Physics}",
    reportNumber = "FERMILAB-CONF-86-021-A",
    journal = "Conf. Proc. C",
    volume = "831228",
    pages = "99--220",
    year = "1983"
}

@article{Fukugita:1986hr,
    author = "Fukugita, M. and Yanagida, T.",
    title = "{Baryogenesis Without Grand Unification}",
    reportNumber = "RIFP-641",
    doi = "10.1016/0370-2693(86)91126-3",
    journal = "Phys. Lett. B",
    volume = "174",
    pages = "45--47",
    year = "1986"
}

@article{Kim:1979if,
    author = "Kim, Jihn E.",
    title = "{Weak Interaction Singlet and Strong CP Invariance}",
    reportNumber = "UPR-0120T",
    doi = "10.1103/PhysRevLett.43.103",
    journal = "Phys. Rev. Lett.",
    volume = "43",
    pages = "103",
    year = "1979"
}

@article{Shifman:1979if,
    author = "Shifman, Mikhail A. and Vainshtein, A. I. and Zakharov, Valentin I.",
    title = "{Can Confinement Ensure Natural CP Invariance of Strong Interactions?}",
    reportNumber = "ITEP-64-1979",
    doi = "10.1016/0550-3213(80)90209-6",
    journal = "Nucl. Phys. B",
    volume = "166",
    pages = "493--506",
    year = "1980"
}

@article{Passarino:1978jh,
    author = "Passarino, G. and Veltman, M. J. G.",
    title = "{One Loop Corrections for e+ e- Annihilation Into mu+ mu- in the Weinberg Model}",
    reportNumber = "Print-79-0284 (UTRECHT)",
    doi = "10.1016/0550-3213(79)90234-7",
    journal = "Nucl. Phys. B",
    volume = "160",
    pages = "151--207",
    year = "1979"
}

@article{Hahn:1998yk,
    author = "Hahn, T. and Perez-Victoria, M.",
    title = "{Automatized one loop calculations in four-dimensions and D-dimensions}",
    eprint = "hep-ph/9807565",
    archivePrefix = "arXiv",
    reportNumber = "UG-FT-87-98, KA-TP-7-1998",
    doi = "10.1016/S0010-4655(98)00173-8",
    journal = "Comput. Phys. Commun.",
    volume = "118",
    pages = "153--165",
    year = "1999"
}

@article{Dohse:2018vqo,
    author = "Dohse, Max",
    title = "{TikZ-FeynHand: Basic User Guide}",
    eprint = "1802.00689",
    archivePrefix = "arXiv",
    primaryClass = "cs.OH",
    month = "1",
    year = "2018"
}

@article{Ellis:2016jkw,
    author = "Ellis, Joshua",
    title = "{TikZ-Feynman: Feynman diagrams with TikZ}",
    eprint = "1601.05437",
    archivePrefix = "arXiv",
    primaryClass = "hep-ph",
    doi = "10.1016/j.cpc.2016.08.019",
    journal = "Comput. Phys. Commun.",
    volume = "210",
    pages = "103--123",
    year = "2017"
}

@article{Sakharov:1967dj,
    author = "Sakharov, A. D.",
    title = "{Violation of CP Invariance, C asymmetry, and baryon asymmetry of the universe}",
    doi = "10.1070/PU1991v034n05ABEH002497",
    journal = "Pisma Zh. Eksp. Teor. Fiz.",
    volume = "5",
    pages = "32--35",
    year = "1967"
}

@article{Minkowski:1977sc,
    author = "Minkowski, Peter",
    title = "{$\mu \to e\gamma$ at a Rate of One Out of $10^{9}$ Muon Decays?}",
    reportNumber = "Print-77-0182 (BERN)",
    doi = "10.1016/0370-2693(77)90435-X",
    journal = "Phys. Lett. B",
    volume = "67",
    pages = "421--428",
    year = "1977"
}

@article{Yanagida:1979as,
    author = "Yanagida, Tsutomu",
    editor = "Sawada, Osamu and Sugamoto, Akio",
    title = "{Horizontal gauge symmetry and masses of neutrinos}",
    reportNumber = "KEK-79-18-95",
    journal = "Conf. Proc. C",
    volume = "7902131",
    pages = "95--99",
    year = "1979"
}

@article{Gell-Mann:1979vob,
    author = "Gell-Mann, Murray and Ramond, Pierre and Slansky, Richard",
    title = "{Complex Spinors and Unified Theories}",
    eprint = "1306.4669",
    archivePrefix = "arXiv",
    primaryClass = "hep-th",
    reportNumber = "PRINT-80-0576",
    journal = "Conf. Proc. C",
    volume = "790927",
    pages = "315--321",
    year = "1979"
}

@article{Mohapatra:1979ia,
    author = "Mohapatra, Rabindra N. and Senjanovic, Goran",
    title = "{Neutrino Mass and Spontaneous Parity Nonconservation}",
    reportNumber = "MDDP-TR-80-060, MDDP-PP-80-105, CCNY-HEP-79-10",
    doi = "10.1103/PhysRevLett.44.912",
    journal = "Phys. Rev. Lett.",
    volume = "44",
    pages = "912",
    year = "1980"
}

@article{Schechter:1980gr,
    author = "Schechter, J. and Valle, J. W. F.",
    title = "{Neutrino Masses in SU(2) x U(1) Theories}",
    reportNumber = "SU-4217-167, COO-3533-167",
    doi = "10.1103/PhysRevD.22.2227",
    journal = "Phys. Rev. D",
    volume = "22",
    pages = "2227",
    year = "1980"
}

@article{Schechter:1981cv,
    author = "Schechter, J. and Valle, J. W. F.",
    title = "{Neutrino Decay and Spontaneous Violation of Lepton Number}",
    reportNumber = "SU-4217-203, COO-3533-203",
    doi = "10.1103/PhysRevD.25.774",
    journal = "Phys. Rev. D",
    volume = "25",
    pages = "774",
    year = "1982"
}

@article{Kajantie:1996mn,
    author = "Kajantie, K. and Laine, M. and Rummukainen, K. and Shaposhnikov, Mikhail E.",
    title = "{Is there a~ hot electroweak phase transition at $m_H \gtrsim m_W$?}",
    eprint = "hep-ph/9605288",
    archivePrefix = "arXiv",
    reportNumber = "CERN-TH-96-126, HD-THEP-96-15, IUHET-333",
    doi = "10.1103/PhysRevLett.77.2887",
    journal = "Phys. Rev. Lett.",
    volume = "77",
    pages = "2887--2890",
    year = "1996"
}

@article{DOnofrio:2015gop,
    author = "D'Onofrio, Michela and Rummukainen, Kari",
    title = "{Standard model cross-over on the lattice}",
    eprint = "1508.07161",
    archivePrefix = "arXiv",
    primaryClass = "hep-ph",
    reportNumber = "HIP-2015-30-TH",
    doi = "10.1103/PhysRevD.93.025003",
    journal = "Phys. Rev. D",
    volume = "93",
    number = "2",
    pages = "025003",
    year = "2016"
}

@article{Campbell:1992jd,
    author = "Campbell, Bruce A. and Davidson, Sacha and Ellis, John R. and Olive, Keith A.",
    title = "{On the baryon, lepton flavor and right-handed electron asymmetries of the universe}",
    eprint = "hep-ph/9302221",
    archivePrefix = "arXiv",
    reportNumber = "CERN-TH-6642-92, ALBERTA-THY-30-92, UMN-TH-1112-92",
    doi = "10.1016/0370-2693(92)91079-O",
    journal = "Phys. Lett. B",
    volume = "297",
    pages = "118--124",
    year = "1992"
}

@article{Cline:1993vv,
    author = "Cline, James M. and Kainulainen, Kimmo and Olive, Keith A.",
    title = "{On the erasure and regeneration of the primordial baryon asymmetry by sphalerons}",
    eprint = "hep-ph/9304321",
    archivePrefix = "arXiv",
    reportNumber = "UMN-TH-1201-93, TPI-MINN-93-16-T",
    doi = "10.1103/PhysRevLett.71.2372",
    journal = "Phys. Rev. Lett.",
    volume = "71",
    pages = "2372--2375",
    year = "1993"
}

@article{Cline:1993bd,
    author = "Cline, James M. and Kainulainen, Kimmo and Olive, Keith A.",
    title = "{Protecting the primordial baryon asymmetry from erasure by sphalerons}",
    eprint = "hep-ph/9401208",
    archivePrefix = "arXiv",
    reportNumber = "UMN-TH-1213-93, TPI-MINN-93-48-T",
    doi = "10.1103/PhysRevD.49.6394",
    journal = "Phys. Rev. D",
    volume = "49",
    pages = "6394--6409",
    year = "1994"
}

@article{Preskill:1982cy,
    author = "Preskill, John and Wise, Mark B. and Wilczek, Frank",
    editor = "Srednicki, M. A.",
    title = "{Cosmology of the Invisible Axion}",
    reportNumber = "HUTP-82-A048, NSF-ITP-82-103",
    doi = "10.1016/0370-2693(83)90637-8",
    journal = "Phys. Lett. B",
    volume = "120",
    pages = "127--132",
    year = "1983"
}

@article{Abbott:1982af,
    author = "Abbott, L. F. and Sikivie, P.",
    editor = "Srednicki, M. A.",
    title = "{A Cosmological Bound on the Invisible Axion}",
    reportNumber = "PRINT-82-0695 (BRANDEIS)",
    doi = "10.1016/0370-2693(83)90638-X",
    journal = "Phys. Lett. B",
    volume = "120",
    pages = "133--136",
    year = "1983"
}

@article{Dine:1982ah,
    author = "Dine, Michael and Fischler, Willy",
    editor = "Srednicki, M. A.",
    title = "{The Not So Harmless Axion}",
    reportNumber = "UPR-0201T",
    doi = "10.1016/0370-2693(83)90639-1",
    journal = "Phys. Lett. B",
    volume = "120",
    pages = "137--141",
    year = "1983"
}

@article{Grzadkowski:2010es,
    author = "Grzadkowski, B. and Iskrzynski, M. and Misiak, M. and Rosiek, J.",
    title = "{Dimension-Six Terms in the Standard Model Lagrangian}",
    eprint = "1008.4884",
    archivePrefix = "arXiv",
    primaryClass = "hep-ph",
    reportNumber = "IFT-9-2010, TTP10-35",
    doi = "10.1007/JHEP10(2010)085",
    journal = "JHEP",
    volume = "10",
    pages = "085",
    year = "2010"
}

@article{Alves:2025owr,
    author = "Alves, Gustavo H. S. and Nishi, Celso C.",
    title = "{Effective description of Nelson-Barr models and the theta parameter}",
    eprint = "2506.03257",
    archivePrefix = "arXiv",
    primaryClass = "hep-ph",
    doi = "10.1007/JHEP09(2025)162",
    journal = "JHEP",
    volume = "09",
    pages = "162",
    year = "2025"
}

@article{Abe:2017sam,
    author = "Abe, Tomohiro and Hisano, Junji and Nagai, Ryo",
    title = "{Model independent evaluation of the Wilson coefficient of the Weinberg operator in QCD}",
    eprint = "1712.09503",
    archivePrefix = "arXiv",
    primaryClass = "hep-ph",
    reportNumber = "IPMU17-0184, TU-1055",
    doi = "10.1007/JHEP03(2018)175",
    journal = "JHEP",
    volume = "03",
    pages = "175",
    year = "2018",
    note = "[Erratum: JHEP 09, 020 (2018)]"
}

@article{Ibe:2021ctf,
    author = "Ibe, Masahiro and Kobayashi, Shin and Nakayama, Yuhei and Shirai, Satoshi",
    title = "{On Stability of Fermionic Superconducting Current in Cosmic String}",
    eprint = "2102.05412",
    archivePrefix = "arXiv",
    primaryClass = "hep-ph",
    reportNumber = "IPMU21-0008",
    doi = "10.1007/JHEP05(2021)217",
    journal = "JHEP",
    volume = "05",
    pages = "217",
    year = "2021"
}

@article{Borsanyi:2016ksw,
    author = "Borsanyi, Sz. and others",
    title = "{Calculation of the axion mass based on high-temperature lattice quantum chromodynamics}",
    eprint = "1606.07494",
    archivePrefix = "arXiv",
    primaryClass = "hep-lat",
    reportNumber = "DESY-16-105",
    doi = "10.1038/nature20115",
    journal = "Nature",
    volume = "539",
    number = "7627",
    pages = "69--71",
    year = "2016"
}

@article{Agrawal:2021dbo,
    author = "Agrawal, Prateek and others",
    title = "{Feebly-interacting particles: FIPs 2020 workshop report}",
    eprint = "2102.12143",
    archivePrefix = "arXiv",
    primaryClass = "hep-ph",
    doi = "10.1140/epjc/s10052-021-09703-7",
    journal = "Eur. Phys. J. C",
    volume = "81",
    number = "11",
    pages = "1015",
    year = "2021"
}

@article{Saikawa:2024bta,
    author = "Saikawa, Ken'ichi and Redondo, Javier and Vaquero, Alejandro and Kaltschmidt, Mathieu",
    title = "{Spectrum of global string networks and the axion dark matter mass}",
    eprint = "2401.17253",
    archivePrefix = "arXiv",
    primaryClass = "hep-ph",
    reportNumber = "KANAZAWA-24-02, MPP-2024-18",
    doi = "10.1088/1475-7516/2024/10/043",
    journal = "JCAP",
    volume = "10",
    pages = "043",
    year = "2024"
}

@article{Benabou:2024msj,
    author = "Benabou, Joshua N. and Buschmann, Malte and Foster, Joshua W. and Safdi, Benjamin R.",
    title = "{Axion Mass Prediction from Adaptive Mesh Refinement Cosmological Lattice Simulations}",
    eprint = "2412.08699",
    archivePrefix = "arXiv",
    primaryClass = "hep-ph",
    reportNumber = "FERMILAB-PUB-24-0912-T",
    doi = "10.1103/6v21-d6sj",
    journal = "Phys. Rev. Lett.",
    volume = "134",
    number = "24",
    pages = "241003",
    year = "2025"
}

@article{Goldstein:2026iuu,
    author = "Goldstein, Samuel and Hill, J. Colin",
    title = "{2{\%} determination of Neff from primordial element abundance, cosmic microwave background, and baryon acoustic oscillation measurements}",
    eprint = "2603.13226",
    archivePrefix = "arXiv",
    primaryClass = "astro-ph.CO",
    doi = "10.1103/5vk8-v1rb",
    journal = "Phys. Rev. D",
    volume = "114",
    number = "2",
    pages = "L021305",
    year = "2026"
}

@article{CMB-HD:2022bsz,
    author = "Aiola, Simone and others",
    collaboration = "CMB-HD",
    title = "{Snowmass2021 CMB-HD White Paper}",
    eprint = "2203.05728",
    archivePrefix = "arXiv",
    primaryClass = "astro-ph.CO",
    reportNumber = "FERMILAB-PUB-22-344-PPD",
    month = "3",
    year = "2022"
}

@article{MacInnis:2023vif,
    author = "MacInnis, Amanda and Sehgal, Neelima and Rothermel, Miriam",
    title = "{Cosmological parameter forecasts for a CMB-HD survey}",
    eprint = "2309.03021",
    archivePrefix = "arXiv",
    primaryClass = "astro-ph.CO",
    doi = "10.1103/PhysRevD.109.063527",
    journal = "Phys. Rev. D",
    volume = "109",
    number = "6",
    pages = "063527",
    year = "2024"
}

@article{MacInnis:2026bct,
    author = "MacInnis, Amanda and Ange, Joshua and Sehgal, Neelima and Kable, Joshua A. and Blackstad, Isabelle",
    title = "{CMB-HD Foregrounds: Simulations, Source Detection, and Foreground Removal}",
    eprint = "2609.16128",
    archivePrefix = "arXiv",
    primaryClass = "astro-ph.CO",
    month = "9",
    year = "2026"
}

@article{DiLuzio:2020wdo,
    author = "Di Luzio, Luca and Giannotti, Maurizio and Nardi, Enrico and Visinelli, Luca",
    title = "{The landscape of QCD axion models}",
    eprint = "2003.01100",
    archivePrefix = "arXiv",
    primaryClass = "hep-ph",
    reportNumber = "DESY 20-036, DESY-20-036",
    doi = "10.1016/j.physrep.2020.06.002",
    journal = "Phys. Rept.",
    volume = "870",
    pages = "1--117",
    year = "2020"
}

@article{Planck:2018jri,
    author = "Akrami, Y. and others",
    collaboration = "Planck",
    title = "{Planck 2018 results. X. Constraints on inflation}",
    eprint = "1807.06211",
    archivePrefix = "arXiv",
    primaryClass = "astro-ph.CO",
    doi = "10.1051/0004-6361/201833887",
    journal = "Astron. Astrophys.",
    volume = "641",
    pages = "A10",
    year = "2020"
}

@article{Fong:2015vna,
    author = "Fong, Chee Sheng",
    title = "{Baryogenesis from Symmetry Principle}",
    eprint = "1508.03648",
    archivePrefix = "arXiv",
    primaryClass = "hep-ph",
    doi = "10.1016/j.physletb.2015.11.055",
    journal = "Phys. Lett. B",
    volume = "752",
    pages = "247--251",
    year = "2016"
}

@article{Buchmuller:2001sr,
    author = "Buchmuller, W. and Plumacher, M.",
    title = "{Spectator processes and baryogenesis}",
    eprint = "hep-ph/0104189",
    archivePrefix = "arXiv",
    reportNumber = "DESY-01-046, OUTP-01-19-P",
    doi = "10.1016/S0370-2693(01)00614-1",
    journal = "Phys. Lett. B",
    volume = "511",
    pages = "74--76",
    year = "2001"
}

@article{Nardi:2005hs,
    author = "Nardi, Enrico and Nir, Yosef and Racker, Juan and Roulet, Esteban",
    title = "{On Higgs and sphaleron effects during the leptogenesis era}",
    eprint = "hep-ph/0512052",
    archivePrefix = "arXiv",
    doi = "10.1088/1126-6708/2006/01/068",
    journal = "JHEP",
    volume = "01",
    pages = "068",
    year = "2006"
}

@article{Garbrecht:2014kda,
    author = {Garbrecht, Bj{\"o}rn and Schwaller, Pedro},
    title = "{Spectator Effects during Leptogenesis in the Strong Washout Regime}",
    eprint = "1404.2915",
    archivePrefix = "arXiv",
    primaryClass = "hep-ph",
    reportNumber = "TUM-HEP-938-14, CERN-PH-TH-2014-059",
    doi = "10.1088/1475-7516/2014/10/012",
    journal = "JCAP",
    volume = "10",
    pages = "012",
    year = "2014"
}

@book{Weinberg:2008zzc,
    author = "Weinberg, Steven",
    title = "{Cosmology}",
    isbn = "978-0-19-852682-7",
    year = "2008"
}

@article{Bedi:2022qrd,
    author = "Bedi, Ravneet S. and Gherghetta, Tony and Pospelov, Maxim",
    title = "{Enhanced EDMs from small instantons}",
    eprint = "2205.07948",
    archivePrefix = "arXiv",
    primaryClass = "hep-ph",
    reportNumber = "UMN-TH-4122/22, FTPI-MINN-22/13",
    doi = "10.1103/PhysRevD.106.015030",
    journal = "Phys. Rev. D",
    volume = "106",
    number = "1",
    pages = "015030",
    year = "2022"
}

@article{Choi:2023bou,
    author = "Choi, Kiwoon and Im, Sang Hui and Jod{\l}owski, Krzysztof",
    title = "{Exploring CP violation beyond the Standard Model and the PQ quality with electric dipole moments}",
    eprint = "2308.01090",
    archivePrefix = "arXiv",
    primaryClass = "hep-ph",
    reportNumber = "CTPU-PTC-23-34",
    doi = "10.1007/JHEP04(2024)007",
    journal = "JHEP",
    volume = "04",
    pages = "007",
    year = "2024"
}

@article{Pospelov:1997uv,
    author = "Pospelov, M.",
    title = "{CP odd interaction of axion with matter}",
    eprint = "hep-ph/9707431",
    archivePrefix = "arXiv",
    reportNumber = "UQAM-PHE-97-04",
    doi = "10.1103/PhysRevD.58.097703",
    journal = "Phys. Rev. D",
    volume = "58",
    pages = "097703",
    year = "1998"
}

@article{DMRadio:2022jfv,
    author = "Brouwer, L. and others",
    collaboration = "DMRadio",
    title = "{Proposal for a definitive search for GUT-scale QCD axions}",
    eprint = "2203.11246",
    archivePrefix = "arXiv",
    primaryClass = "hep-ex",
    doi = "10.1103/PhysRevD.106.112003",
    journal = "Phys. Rev. D",
    volume = "106",
    number = "11",
    pages = "112003",
    year = "2022"
}

@article{DMRadio:2023igr,
    author = "AlShirawi, A. and others",
    collaboration = "DMRadio",
    title = "{Electromagnetic modeling and science reach of DMRadio-m3}",
    eprint = "2302.14084",
    archivePrefix = "arXiv",
    primaryClass = "hep-ex",
    doi = "10.1103/bwgd-kxsb",
    journal = "Phys. Rev. D",
    volume = "112",
    number = "5",
    pages = "052001",
    year = "2025"
}

@article{Ankel:2026zrv,
    author = "Ankel, V. and others",
    title = "{DMRadio-Core: A new approach for GUT-scale axion searches}",
    eprint = "2604.16602",
    archivePrefix = "arXiv",
    primaryClass = "hep-ex",
    doi = "10.1103/rwv6-8hr3",
    journal = "Phys. Rev. D",
    volume = "114",
    number = "9",
    pages = "092004",
    year = "2026"
}

@article{Alesini:2023qed,
    author = "Alesini, David and others",
    title = "{The future search for low-frequency axions and new physics with the FLASH resonant cavity experiment at Frascati National Laboratories}",
    eprint = "2309.00351",
    archivePrefix = "arXiv",
    primaryClass = "physics.ins-det",
    reportNumber = "CA21106; CA21136",
    doi = "10.1016/j.dark.2023.101370",
    journal = "Phys. Dark Univ.",
    volume = "42",
    pages = "101370",
    year = "2023"
}

@article{Cohen:1992yh,
    author = "Cohen, Andrew G. and Kaplan, D. B. and Nelson, A. E.",
    title = "{Debye screening and baryogenesis during the electroweak phase transition}",
    eprint = "hep-ph/9206214",
    archivePrefix = "arXiv",
    reportNumber = "UCSD-PTH-92-19, BU-HEP-92-20",
    doi = "10.1016/0370-2693(92)91640-U",
    journal = "Phys. Lett. B",
    volume = "294",
    pages = "57--62",
    year = "1992"
}

@article{Antaramian:1993nt,
    author = "Antaramian, Aram and Hall, Lawrence J. and Rasin, Andrija",
    title = "{Hypercharge and the cosmological baryon asymmetry}",
    eprint = "hep-ph/9311279",
    archivePrefix = "arXiv",
    reportNumber = "LBL-34827, UCB-PTH-93-31",
    doi = "10.1103/PhysRevD.49.3881",
    journal = "Phys. Rev. D",
    volume = "49",
    pages = "3881--3885",
    year = "1994"
}

@article{Fukuda:2014xqa,
    author = "Fukuda, Hajime and Matsumoto, Shigeki and Mukhopadhyay, Satyanarayan",
    title = "{Asymmetric dark matter in early Universe chemical equilibrium always leads to an antineutrino signal}",
    eprint = "1411.4014",
    archivePrefix = "arXiv",
    primaryClass = "hep-ph",
    reportNumber = "IPMU14-0341",
    doi = "10.1103/PhysRevD.92.013008",
    journal = "Phys. Rev. D",
    volume = "92",
    number = "1",
    pages = "013008",
    year = "2015"
}

@article{Khlebnikov:1988sr,
    author = "Khlebnikov, S. Yu. and Shaposhnikov, M. E.",
    title = "{The Statistical Theory of Anomalous Fermion Number Nonconservation}",
    doi = "10.1016/0550-3213(88)90133-2",
    journal = "Nucl. Phys. B",
    volume = "308",
    pages = "885--912",
    year = "1988"
}

@article{Hahn-Woernle:2009jyb,
    author = "Hahn-Woernle, F. and Plumacher, M. and Wong, Y. Y. Y.",
    title = "{Full Boltzmann equations for leptogenesis including scattering}",
    eprint = "0907.0205",
    archivePrefix = "arXiv",
    primaryClass = "hep-ph",
    reportNumber = "CERN-PH-TH-2009-107, MPP-2009-85, PITHA-09-15",
    doi = "10.1088/1475-7516/2009/08/028",
    journal = "JCAP",
    volume = "08",
    pages = "028",
    year = "2009"
}

@article{Nardi:2007jp,
    author = "Nardi, Enrico and Racker, Juan and Roulet, Esteban",
    title = "{CP violation in scatterings, three body processes and the Boltzmann equations for leptogenesis}",
    eprint = "0707.0378",
    archivePrefix = "arXiv",
    primaryClass = "hep-ph",
    doi = "10.1088/1126-6708/2007/09/090",
    journal = "JHEP",
    volume = "09",
    pages = "090",
    year = "2007"
}

@article{Blanchet:2012bk,
    author = "Blanchet, Steve and Di Bari, Pasquale",
    title = "{The minimal scenario of leptogenesis}",
    eprint = "1211.0512",
    archivePrefix = "arXiv",
    primaryClass = "hep-ph",
    doi = "10.1088/1367-2630/14/12/125012",
    journal = "New J. Phys.",
    volume = "14",
    pages = "125012",
    year = "2012"
}
\bibliographystyle{JHEP}
\end{document}